\documentclass[
 reprint, floatfix,
superscriptaddress,
 amsmath,amssymb,
 aps,
prb,
]{revtex4-2}

\usepackage[T1]{fontenc}
\usepackage{graphicx}
\usepackage{dcolumn}
\usepackage{bm}
\usepackage{braket}
\usepackage{booktabs}
\usepackage{makecell}
\usepackage{placeins}
\usepackage[percent]{overpic}

\begin{document}

\title{Dipolar Ising coupling between electron and hole spin qubits in ambipolar SiMOS quantum dots}

\author{Declan Walden}
\affiliation{Institute for Quantum Computing, University of Waterloo,
Waterloo, Ontario N2L 3G1, Canada}
\affiliation{Department of Physics and Astronomy, University of Waterloo,
Waterloo, Ontario N2L 3G1, Canada}

\author{Bohdan Khromets}
\affiliation{Institute for Quantum Computing, University of Waterloo,
Waterloo, Ontario N2L 3G1, Canada}
\affiliation{Department of Physics and Astronomy, University of Waterloo,
Waterloo, Ontario N2L 3G1, Canada}

\author{Jonathan Baugh}
\affiliation{Institute for Quantum Computing, University of Waterloo,
Waterloo, Ontario N2L 3G1, Canada}
\affiliation{Department of Chemistry, University of Waterloo,
Waterloo, Ontario N2L 3G1, Canada}

\date{December 8, 2026}

\begin{abstract}
Electron and hole spin qubits offer complementary capabilities for silicon quantum processors, motivating architectures that combine electron-mediated quantum information transport with electrically controlled hole-spin processing. We propose a longitudinal electric dipole-dipole interaction between spatially separated electron and hole spin qubits in adjacent ambipolar SiMOS double quantum dots. A magnetic field gradient and site-dependent hole $g$-tensors generate spin-conditioned charge dipoles, producing a direct Ising coupling $f_{ZZ}$. For representative device parameters, we estimate a screened coupling of order 20 MHz and an entangling gate duration of tens of nanoseconds. At the symmetric bias point, the first-order detuning sensitivity of the interaction is strongly suppressed, while individual qubit frequencies remain charge sensitive. Simultaneous refocusing of both spins suppresses local dephasing while preserving the entangling interaction. Stronger tunnel coupling reduces leading-order tunnel-noise sensitivity but weakens the spin-conditioned dipoles and lengthens the gate, producing a tradeoff between gate speed and charge-noise-induced error. For the refocused gate, fidelity depends on the detuning-noise spectrum sampled by the control pulses. For the reference gate and the independent $1/f^{\alpha}$ noise spectra considered, the predicted 99\% fidelity threshold corresponds to a detuning-noise amplitude spectral density of approximately $20~\mathrm{peV}/\sqrt{\mathrm{Hz}}$ at 30 MHz. Correlated electrical fluctuations can suppress gate errors through interaction-mediated detuning noise cancellation and potentially through opposite responses of electron and hole tunnel couplings to a common fluctuation. We propose state-dependent electric dipole spin resonance spectroscopy as an experimental test of the interaction.

\begin{description}
\item[Keywords] Electron Spin Qubits, Hole Spin Qubits, Ambipolar Devices, SiMOS, Dipolar Coupling, CZ Gates, Charge Noise
\end{description}
\end{abstract}

\maketitle


\section{Introduction}

Semiconductor spin qubits provide a compelling route toward scalable quantum
information processing because they combine long coherence times, small device
footprints, and compatibility with advanced semiconductor fabrication
\cite{Loss1998,Kane1998,Hanson2007,Zwanenburg2013,Burkard2023}.
Silicon is especially attractive because isotopic purification can suppress
hyperfine dephasing, while metal-oxide-semiconductor and Si/SiGe platforms
offer a path toward dense, gate-defined quantum-dot arrays
\cite{Veldhorst2017,Li2018,Vandersypen2017}.  In recent years,
silicon spin qubits have reached high-fidelity single-qubit control and
two-qubit gates at or above commonly discussed fault-tolerance thresholds
\cite{Veldhorst2014,Yoneda2018, Yoneda2021, Noiri2022, Zwerver2023,Mills2022, Xue2022}.  A remaining
challenge is architectural: scalable processors require entangling interactions
that are fast, electrically tunable, compatible with compact gate layouts, and
not prohibitively sensitive to charge noise.

This challenge reflects a basic tension in the design of spin qubits.  The weak
coupling of spins to electric fields helps protect coherence, but electrical
control, addressability, and long-distance coupling generally require some
degree of spin-charge hybridization.  Exchange coupling provides fast local, nearest-neighbor,
two-qubit gates, while electrostatic, floating-gate, microwave-resonator, and
spin-photon approaches have been explored to extend or mediate interactions
between separated qubits
\cite{Shulman2012,Trifunovic2012,Srinivasa2015,Mi2018,Samkharadze2018,
Borjans2020, Geyer2024}.  A related strategy is to deliberately generate a
spin-dependent electric dipole in a double quantum dot, as in flopping-mode
spin qubits and transverse-sweet-spot singlet-triplet qubits
\cite{Croot2020,Benito2019,AbadilloUriel2019TransverseSweetSpot}.  Such approaches can enhance
electric coupling between spins, but the same spin-charge admixture that
increases the interaction also exposes the qubit to electrical noise. One example of this is a flopping-mode qubit \cite{Benito2019}. The
central design problem is therefore to engineer a large conditional electric
dipole while retaining operating points that suppress the most damaging noise
channels.

Ambipolar silicon devices offer a natural setting for addressing this problem.
Electron spin qubits in silicon are now highly developed, whereas hole spin
qubits provide strong intrinsic spin-orbit coupling and electric-field-sensitive $g$ tensors that enable all-electrical control and new sweet-spot mechanisms \cite{Fang2023,Crippa2018,Venitucci2018,Liles2018} and \cite{Hendrickx2020, Hendrickx2021} in Ge. Ambipolar quantum-dot devices have demonstrated that electrons and holes can be confined, tuned, and charge-sensed within closely related silicon device geometries \cite{Betz2014,SousaDeAlmeida2020, Duan2021, Jin2023}. 
Unlike two electrons or two holes, an electron and a hole in separate quantum dots have no tunnel-mediated exchange interaction since they occupy different bands. A native electron-hole gate must therefore be electrostatic in nature or mediated by a resonator in the proposed spatially separated configuration. This suggests using electrons and holes not merely as alternative qubit modalities, but as complementary spin-electric transducers in a single SiMOS architecture: an electron double quantum dot can acquire a spin-dependent electric dipole through a magnetic-field gradient, while a hole double quantum dot can acquire one through site-dependent $g$-factor anisotropy.

Capacitive coupling between electron flopping-mode spin qubits \cite {Wolfe2017}, including a longitudinal Ising interaction generated by magnetic-field gradients, was proposed by Cayao et al. \cite{Cayao2020}. Here we adopt an electron-hole implementation of this mechanism in an ambipolar SiMOS device, motivated by the complementary roles of mobile electron spins and electrically controlled stationary hole spins. We account for the hole's site-dependent $g$-tensors and evaluate the screened interaction and refocused gate performance under electrical noise. In the electron double dot, a micromagnet-induced longitudinal
Zeeman-energy difference shifts the effective detuning in a spin-dependent
manner; in the hole double dot, the analogous shift is produced by the local
difference in hole Zeeman energy, with contributions from both the longitudinal
field gradient and the site-dependent hole $g$ factor arising from $g$-matrix
anisotropy. Near the symmetric charge bias point, each spin state therefore
displaces the charge centroid of its double dot, generating a spin-conditioned
electric dipole. The screened electrostatic interaction between these two
dipoles produces an effective Ising Hamiltonian, 
$H_{ZZ}=h f_{ZZ}S_z^{(e)}S_z^{(h)}
= h f_{ZZ}\sigma_z^{(e)}\sigma_z^{(h)}/4$, where
$S_z^{(q)}=\sigma_z^{(q)}/2$. The coupling scales as
$f_{ZZ}\propto \eta_{\rm scr}\delta z_e\delta z_h/R^3$, where $R$ is the
electron--hole dipole separation and $\eta_{\rm scr}$ accounts for screening
by the metal gates and dielectric stack. Experiments on hole quantum dots demonstrate a strong dependence of the hole $g$-tensor on confinement potential, electric field, and local strain, indicating that neighboring dots are expected to possess different effective $g$-factors \cite{Hendrickx2021, Camenzind2022, Liles2021}. We employ the dot-resolved $g$-tensors measured in a planar MOS hole DQD by Liles et al \cite{Liles2024}. Importantly, they come from a different device, are not uniquely assigned to physical dots, and should merely serve as an experimentally informed input, not as a property of the modeled device. For representative SiMOS parameters,
including $R=185~{\rm nm}$, $t_c/h=13~{\rm GHz}$, $B=0.2~{\rm T}$,
and a $0.40$-mT/nm longitudinal gradient, and
$\eta_{\rm scr}=0.41$, we estimate $|f_{ZZ}|\simeq 21~{\rm MHz}$, corresponding
to an entangling $R_{ZZ}(\pi/2)$ gate time of about $24~{\rm ns}$. The
interaction can be detected spectroscopically: when the coupling is active,
the EDSR resonance of either qubit is conditionally shifted by the spin state
of the other, producing a state-dependent splitting $\Delta f_{\rm EDSR}=|f_{ZZ}|$.

We also analyze gate performance using a controlled perturbative model of charge noise, a leading source of dephasing and gate error in semiconductor spin qubits \cite{Culcer2009,Bermeister2014,Freeman2016,Petit2018, Chan2018, Wuetz2023,
Struck2020}. At the symmetric operating
point, fluctuations in detuning enter the dipolar coupling only to second order and tunnel-coupling fluctuations enter to first order, but the individual qubit frequencies remain charge sensitive. We address the latter problem with an always-on CPMG-2 gate with short-CORPSE hole pulses calibrated in the full spin-charge model. Moreover, increasing the tunnel couplings reduces sensitivity to electrical noise but weakens the dipoles and lengthens the entangling gate. We present a noise analysis of the calibrated gate---we derive the resulting optimal tunnel couplings for $1/f^{\alpha}$ charge noise, identify the dependence on device geometry and noise asymmetry, and derive model-dependent gate error requirements as functions of the detuning and tunnel noise spectra and identify the parameter regimes in which the modeled gate attains a specified fidelity target.

The remainder of the paper is organized as follows. Section~\ref{sec:model} derives the spin-dependent dipoles and the effective $ZZ$ interaction.  Section~\ref{sec:device} presents the device geometry, estimates the screened coupling strength in a realistic ambipolar SiMOS device, and discusses the EDSR signature for experiments. Section~\ref{sec:noise} treats charge-noise-induced gate errors and optimizes the operating point, and Section~\ref{sec:discussion} discusses experimental requirements and outlook.

\section{Theory of electron--hole dipolar Ising coupling}
\label{sec:model}
\subsection{System Hamiltonian}
\label{sec:model_ham}
We model each double quantum dot (DQD), $q\in\{e,h\}$, using the two
lowest localized orbital states $\{\ket{L_q},\ket{R_q}\}$.  In this basis,
the charge Hamiltonian is
\begin{equation}
    H_{\mathrm{orb}}^{(q)}
    =
    \frac{\varepsilon_q}{2}\tau_z^{(q)}
    +
    t_{c,q}\tau_x^{(q)},
    \label{eq:single_dqd_hamiltonian}
\end{equation}
where $\varepsilon_q$ is the detuning, defined as the energy difference
between the left and right orbitals, and $t_{c,q}$ is the intra-DQD tunnel
coupling.  We take
$\tau_z^{(q)}\ket{L_q}=\ket{L_q}$ and
$\tau_z^{(q)}\ket{R_q}=-\ket{R_q}$.  The orbital eigenstates of
Eq.~\eqref{eq:single_dqd_hamiltonian} are denoted by
$\ket{g_q}$ and $\ket{e_q}$ \cite{Benito2019}.

We now include the longitudinal Zeeman terms, retaining only the component
parallel to the spin quantization axis.  Let the local longitudinal field in
DQD $q$ be
\begin{equation}
    B_{\parallel,L/R}^{(q)}
    =
    \bar B_{\parallel,q}
    \pm
    \frac{\Delta B_{\parallel,q}}{2},
    \label{eq:local_fields}
\end{equation}
where $\Delta B_{\parallel,q}=B_{\parallel,L}^{(q)}-B_{\parallel,R}^{(q)}$.
For a smooth micromagnet field,
$\Delta B_{\parallel,q}\simeq (\partial B_{\parallel}/\partial z)d_q$,
where $d_q$ is the interdot spacing of DQD $q$ \cite{Tokura2006,Yoneda2018}.
For the electron DQD we take the longitudinal $g$ factor to be site
independent. The left--right electron Zeeman-energy difference is therefore
\begin{equation}
    \Delta E_{Z,e}
    =
    g_e\mu_B\Delta B_{\parallel,e}.
    \label{eq:electron_zeeman_difference}
\end{equation}

For the hole DQD, we introduce dot-resolved $g$ tensors and
local magnetic fields
\begin{equation}
    \overset{\leftrightarrow}{\mathbf{g}}_{h,L/R}
    = \overset{\leftrightarrow}{\mathbf{g}}_h
    \pm \tfrac12\delta\overset{\leftrightarrow}{\mathbf{g}}_h,
    \qquad
    \mathbf B_{L/R}
    = \mathbf B \pm \tfrac12\Delta\mathbf B,
\end{equation}
where $\ \overset{\leftrightarrow}{\mathbf{g}}_{h,L/R}$ and $\mathbf B$ denote
the dot-averaged quantities, while
$\delta\overset{\leftrightarrow}{\mathbf{g}}_h,$ and $\Delta\mathbf B$
denote their left-right differences. We hold the dot-resolved $g$ tensors fixed at the experimentally determined $g$-tensors from Ref.~\cite{Liles2024}, which serve as reference values for our device. 

Taking $\tau_z^{(h)}=+1$ ($-1$) for the left (right) dot,
the hole Zeeman Hamiltonian can be written as
\begin{equation}
    H_{Z,h}
    = \left(
        \mathbf h_{h,0}
        + \delta\mathbf h_h\,\tau_z^{(h)}
      \right)\cdot\boldsymbol\sigma^{(h)},
\end{equation}
with
\begin{equation}
\begin{aligned}
    \mathbf h_{h,0}
    &= \frac{\mu_B}{2}
       \left(
          \overset{\leftrightarrow}{\mathbf{g}}_h\mathbf B
           + \frac14\delta\overset{\leftrightarrow}{\mathbf{g}}_h
             \Delta\mathbf B
       \right),\\
    \delta\mathbf h_h
    &= \frac{\mu_B}{4}
       \left(
          \overset{\leftrightarrow}{\mathbf{g}}_h\Delta\mathbf B
           + \delta\overset{\leftrightarrow}{\mathbf{g}}_h\mathbf B
       \right),
\end{aligned}
\end{equation}
so that in the eigenframe of $\mathbf h_{h,0}$ ($\hat{\mathbf n}=\mathbf h_{h,0}/|\mathbf h_{h,0}|$) $E_{Z,h}=2|\mathbf h_{h,0}|$, $\delta\varepsilon^\parallel_h=2\,\delta\mathbf h_{h}\cdot\hat{\mathbf n}$ and $\delta\varepsilon^\perp_h=2|\delta\mathbf h_h-(\delta\mathbf h_{h}\cdot\hat{\mathbf n})\hat{\mathbf n}|$. We neglect $\delta \varepsilon^{\perp}_h$ for the present discussion but return to it later in Section IV. The first term of $\delta\mathbf h_h$ is the gradient contribution, the second the $g$-tensor difference.
The corresponding hole Zeeman-energy difference is
\begin{equation}
\begin{aligned}
    \Delta E_{Z,h}
    &=
    \mu_B
    \hat{\mathbf n}\cdot\left(
    \overset{\leftrightarrow}{\mathbf{g}}_{h,L}\mathbf B_{h,L}
    -
     \overset{\leftrightarrow}{\mathbf{g}}_{h,R} \mathbf B_{h,R}
    \right)  \\
    &= 4  \hat{\mathbf n} \cdot \delta \mathbf h.
\end{aligned}
\label{eq:hole_zeeman_difference}
\end{equation}
Thus the hole spin-dependent detuning contains both the micromagnet-induced
longitudinal field gradient and the site-dependent hole $g$ factor; depending
on the device parameters, the latter may provide the dominant contribution
\cite{Fang2023,Crippa2018,Venitucci2018}.

For a fixed spin eigenvalue $s=\pm 1$ of $\sigma_z^{(q)}$, the longitudinal
Zeeman-energy difference acts as a spin-dependent detuning shift,
\begin{equation}
    \varepsilon_{q,s}
    =
    \varepsilon_q
    +
    s\,\delta\varepsilon^{\parallel}_q,
    \qquad
    \delta\varepsilon^{\parallel}_q
    =
    \frac{\Delta E_{Z,q}}{2}.
    \label{eq:spin_dependent_detuning}
\end{equation}
Equivalently,
\begin{equation}
    \begin{aligned}
    \delta\varepsilon^{\parallel}_e
    &= \frac{1}{2}g_e\mu_B\Delta B_{\parallel,e},\\
    \delta\varepsilon^{\parallel}_h
    &= \frac{\mu_B}{2}
    \left(
        \bar g_h\Delta B_{\parallel,h}
        + \bar B_{\parallel,h}\delta g_h
    \right).
    \end{aligned}
    \label{eq:detuning_shifts}
\end{equation}

For $\Delta B_{\parallel} = 30$ mT ($0.4$ mT/nm across $d_e = 75$ nm), we estimate $\delta \varepsilon^{\parallel}_e = 1.73 \text{ }\mu$eV and $\delta \varepsilon^{\parallel}_h = 4.23 \text{ }\mu$eV.
The resulting longitudinal Hamiltonian for the coupled electron--hole system
can be written compactly as
\begin{equation}
\begin{aligned}
H_{\text{loc}}
&= \sum_{q\in\{e,h\}}
\Bigg[
    \frac{\varepsilon_q}{2}\tau_z^{(q)}
    + t_{c,q}\tau_x^{(q)}\\
&\qquad
    + \frac{E_{Z,q}}{2}\sigma_z^{(q)}
    + \frac{\delta\varepsilon^{\parallel}_q}{2}
    \tau_z^{(q)}\sigma_z^{(q)}
\Bigg],
\end{aligned}
\label{eq:full_hamiltonian}
\end{equation}
where $E_{Z,q}$ is the average Zeeman splitting in DQD $q$.  Explicitly,
$E_{Z,e}=g_e\mu_B\bar B_{\parallel,e}$, while
$E_{Z,h}=\mu_B\overline{g_h B_{\parallel,h}}$, with
\begin{equation}
    \overline{g_h B_{\parallel,h}}
    =
    \frac{
    g_{h,L}B_{\parallel,L}^{(h)}
    +
    g_{h,R}B_{\parallel,R}^{(h)}
    }{2}.
    \label{eq:avg_zeeman_energy}
\end{equation}
The average Zeeman terms set the qubit transition frequencies, whereas the
$\tau_z^{(q)}\sigma_z^{(q)}$ terms generate the spin-dependent charge
displacements used below \cite{Teske2023}.

For electrons, $\sigma^{(e)}$ acts in the usual
$\{\ket{\uparrow},\ket{\downarrow}\}$ spin basis.  For holes,
$\sigma^{(h)}$ acts in the effective heavy-hole pseudospin basis
$\{\ket{\Uparrow},\ket{\Downarrow}\}$ spanning the lowest Kramers doublet
\cite{Fang2023}.  We assume that the site-dependent part of the
Zeeman energy is small compared with the orbital splitting,
$|\delta\varepsilon^{\parallel}_q|\ll 2t_{c,q}$, so that it can be treated as a weak
spin-dependent detuning perturbation.  This condition does not require the
average Zeeman splitting $E_{Z,q}$ itself to be small compared with
$t_{c,q}$.  We also assume that the lowest hole Kramers doublet is well
separated from higher hole states, justifying the effective pseudospin
description used here \cite{RodriguezMena2026SweetSpotProtection}.

\subsection{Spin-dependent electric dipoles and their coupling}
\label{sec:dipole_intro}
The spin-dependent detuning shift derived above displaces the charge
centroid of each DQD in a spin-dependent manner.  We define the charge
centroid of DQD $q$ as
\begin{equation}
    \langle z \rangle_q(\varepsilon_q)
    =
    \frac{d_q}{2}\langle \tau_z^{(q)} \rangle,
    \label{eq:charge_centroid_def}
\end{equation}
where $d_q$ is the interdot spacing.  With the convention
$\tau_z^{(q)}\ket{L_q}=\ket{L_q}$ and
$\tau_z^{(q)}\ket{R_q}=-\ket{R_q}$, the ground-state centroid is
\begin{equation}
    \langle z \rangle_q(\varepsilon_q)
    =
    -\frac{d_q}{2}
    \frac{\varepsilon_q}
    {\sqrt{\varepsilon_q^2+4t_{c,q}^2}} .
    \label{eq:charge_centroid_gs}
\end{equation}

The relevant spin-electric response is the sensitivity of the centroid to
detuning.  We define the longitudinal centroid susceptibility as
\begin{equation}
    \mathcal{\chi}_{z,q}(\varepsilon_q)
    =
    \frac{\partial \langle z\rangle_q}{\partial \varepsilon_q}
    =
    -\frac{d_q}{2}
    \frac{4t_{c,q}^2}
    {\left(\varepsilon_q^2+4t_{c,q}^2\right)^{3/2}} .
    \label{eq:centroid_susceptibility}
\end{equation}
Its magnitude is maximal at the symmetric point,
\begin{equation}
    |\mathcal{\chi}_{z,q}(0)|=\frac{d_q}{4t_{c,q}} .
    \label{eq:centroid_susceptibility_symmetry}
\end{equation}
We work in the regime $|\delta\varepsilon^{\parallel}_q|\ll 2t_{c,q}$, so that the
spin-dependent displacement is small compared with the interdot spacing and
a linear-response treatment is valid.

For a fixed spin eigenvalue $s_q=\pm 1$, the centroid is
\begin{equation}
    \langle z\rangle_{q,s_q}
    =
    \langle z\rangle_q(\varepsilon_q+s_q\delta\varepsilon^{\parallel}_q)
    \simeq
    \langle z\rangle_q(\varepsilon_q)
    +
    s_q\,\delta z_q(\varepsilon_q),
    \label{eq:spin_dependent_centroid}
\end{equation}
where
\begin{equation}
    \delta z_q(\varepsilon_q)
    =
    \mathcal{\chi}_{z,q}(\varepsilon_q)\,\delta\varepsilon^{\parallel}_q .
    \label{eq:centroid_shift_general}
\end{equation}
At the symmetric point,
\begin{equation}
    \delta z_q(0)
    =
    -\frac{d_q}{4t_{c,q}}\delta\varepsilon^{\parallel}_q.
    \label{eq:centroid_shift_symmetry}
\end{equation}
Thus the static charge dipole vanishes at $\varepsilon_q=0$, but the
spin-dependent dipole response is maximal there.

The spin-conditioned electric dipole of each DQD is
\begin{equation}
    \boldsymbol{\delta p}_q
    =
    Q_q\,\delta z_q\,\hat{\mathbf d}_q ,
    \label{eq:spin_electric_dipole}
\end{equation}
where $Q_e = -e$, $Q_h = +e$, and $\hat{\mathbf d}_q$ is the DQD axis.  Any sign associated
with the carrier charge or dipole orientation is included in the signed
quantity $\boldsymbol{\delta p}_q$; the gate speed depends only on the
magnitude of the resulting $ZZ$ interaction.

Let $\mathbf R$ connect the centers of the two spin-dependent dipoles, with
$R=|\mathbf R|$.  In the collinear device geometry considered below,
\begin{equation}
    R
    =
    r_{\rm inner}
    +
    \frac{d_e+d_h}{2},
    \label{eq:R_definition}
\end{equation}
where $r_{\rm inner}$ is the separation between the two inner dots.  In a
homogeneous medium with permittivity $\epsilon_{\text{eff}}$, the bare dipole-dipole
interaction is given by
\begin{equation}
\begin{aligned}
    \mathcal J_{zz}^{(0)}
    &=
    \frac{1}{4\pi\epsilon_{\text{eff}} R^3}
    \left[
    \boldsymbol{\delta p}_e\cdot\boldsymbol{\delta p}_h
    -
    3
    \left(\boldsymbol{\delta p}_e\cdot\hat{\mathbf R}\right)
    \left(\boldsymbol{\delta p}_h\cdot\hat{\mathbf R}\right)
    \right].
    \label{eq:dipole_dipole_general}
\end{aligned}
\end{equation}
For dipoles aligned with $\mathbf R$, Eq.~\eqref{eq:dipole_dipole_general}
reduces to
\begin{equation}
    \mathcal J_{zz}^{(0)}
    = K^{(0)}\tau^{(e)}_{z}\tau^{(h)}_z, \  K^{(0)} = \frac{e^2d_ed_h}{8\pi\epsilon_{\text{eff}} R^3}
    \label{eq:dipole_dipole_collinear}
\end{equation}

For the bare collinear geometry, transforming the orbital operators to spin-spin operators yields (see Supplementary)
\begin{equation}
        H_{ZZ}^{(0)}
    =
   \frac{hf^{(0)}_{ZZ}}{4}
    \sigma_z^{(e)}\sigma_z^{(h)}, \ f_{ZZ}^{(0)}
    =
    \frac{2e^2}{\pi\epsilon_{\text{eff}} h}
    \frac{\delta z_e\delta z_h}{R^3}.
    \label{eq:dipolar_frequency_bare}
\end{equation}
The sign of $f_{ZZ}$ depends on the relative dipole orientation; below we
quote $|f_{ZZ}|$ when discussing gate speeds.
Using Eq.~\eqref{eq:centroid_shift_symmetry}, this becomes
\begin{equation}
\begin{aligned}
    |f_{ZZ}^{(0)}|
    &=
    \frac{e^2}{8\pi\epsilon_{\text{eff}} h}
    \frac{d_e d_h}{R^3}
    \frac{|\delta\varepsilon^{\parallel}_e\delta\varepsilon^{\parallel}_h|}
    {t_{c,e}t_{c,h}}.
    \label{eq:dipolar_frequency_symmetry}
\end{aligned}
\end{equation}
This relation separates the geometric and local-detuning response contributions to the coupling. At fixed spin-dependent detuning shifts, the coupling scales as
$R^{-3}$ and as $d_e d_h/(t_{c,e}t_{c,h})$.  The interaction is therefore
especially sensitive to the inter-DQD separation and to fluctuations in the
tunnel couplings.

Define the quantum capacitance matrix \cite{Secchi2023Multidimensional}
\begin{equation}
    \chi^{\text{orb}}_{qr} = - \frac{\partial^2 E_{\text{gs}}}{\partial \varepsilon_q \partial \varepsilon_r} \bigg |_{\mathbf{\varepsilon} = 0}, \ q,r \in \{e, h\},
    \label{eq:q_cap_matrix}
\end{equation}
where $E_\text{gs}$ is the lowest energy eigenvalue of the orbital Hamiltonian.
Direct diagonalization gives
\begin{equation}
    \begin{aligned}
    \chi^{\text{orb}}_{eh/he}
    &= -\frac{K^{(0)}}{4t_{c,e}t_{c,h}},\\
    \chi^{\text{orb}}_{qq}
    &= \frac{t_{c,r}S + {K^{(0)}}^2}
    {4t_{c,q}t_{c,r}Q},\\
    K^{(0)}
    &= \frac{e^2d_ed_h}
    {8\pi\epsilon_{\text{eff}}R^3},
    \end{aligned}
    \label{eq:chi_relations}
\end{equation}
where $S = t_{c,e} + t_{c,h}$ and $Q=\sqrt{S^2+{K^{(0)}}^2}$.
Near the symmetry point,
\begin{equation}
    E_{\text{gs}}(\boldsymbol{\varepsilon}) = E_\text{gs}(0) - \frac{1}{2}\bm{\varepsilon}^{T}\bm{\chi}^{\text{orb}}\bm{\varepsilon}+O(\varepsilon^4)
    \label{eq:symm_point_expansion},
\end{equation}
Substituting the spin-conditioned detuning shifts in Eq.~\eqref{eq:symm_point_expansion} approximately yields the following qubit frequency responses in the weak-coupling limit
\begin{equation}
\begin{aligned}
    D_{qq} &=\ \frac{\partial f_q}{\partial \varepsilon_q} \bigg |_0 \simeq -\frac{\delta \varepsilon^{\parallel}_q}{2ht_{c,q}}\\
    D_{q r} &= \frac{\partial f_q}{\partial \varepsilon_{r}} \bigg |_0 \simeq \frac{f_{ZZ}}{2 \delta {\varepsilon^{||}_{r}}}, \ q \neq r,
    \label{eq:susceptibilities}
\end{aligned}
\end{equation}
where $f_q$ is the qubit frequency. The first equation in Eq.~\eqref{eq:susceptibilities} describes the local qubit frequency charge susceptibility, whereas the second is what we refer to as interaction-mediated partner-dot detuning transduction. This term can produce correlated qubit-frequency fluctuations (see Supplementary). In the weak-interaction regime $(K \ll t_c)$, this term is perturbatively small. It then follows that 
\begin{equation}
    |f^{(0)}_{ZZ}| =\frac{4\delta \varepsilon^{||}_e\delta \varepsilon^{||}_h}{h}\frac{\partial^2 E_{\text{gs}}}{\partial \varepsilon_e \partial \varepsilon_h} + O(\delta \varepsilon^4) \approx 4K^{(0)}hD_{ee}D_{hh},
\end{equation}
which also derives from the cross term in Eq.~\eqref{eq:symm_point_expansion}. Thus, the same response that produces the desired dipolar interaction also determines the local and partner-dot electrical susceptibilities. The above equation also exposes an important constraint of this coupling mechanism: simultaneous local detuning sweet spots $(D_e = D_h =0)$
are incompatible with a finite $f_{ZZ}^{(0)}$. In other words, finite $ZZ$ requires nonzero local spin-electric response. This motivates distributing the spin-electric susceptibility between the two qubits according to their respective noise responses. This constraint will have important consequences for charge noise, as will be discussed in Section IV.

In the modeled SiMOS gate stack, metallic gates and dielectric interfaces screen
the electrostatic interaction.  We account for this by introducing a
geometry-dependent screening factor $0<\eta_{\rm scr}\leq 1$ and writing
\begin{equation}
    \mathcal J_{zz}
    =
    \eta_{\rm scr}\mathcal J_{zz}^{(0)},
    \qquad
    f_{ZZ}
    =
    \eta_{\rm scr}f_{ZZ}^{(0)} .
    \label{eq:dipolar_screened_frequency}
\end{equation}
The numerical calculation of $\eta_{\rm scr}$ for the ambipolar SiMOS gate
stack is discussed in Sec.~\ref{sec:screening}.

The longitudinal interaction implements an entangling $ZZ$ rotation directly.
Using the convention
$R_{ZZ}(\theta)\equiv
\exp[-i\theta\sigma_z^{(e)}\sigma_z^{(h)}/2]$, evolution under
Eq.~\eqref{eq:dipolar_frequency_bare} gives
$U(t)=R_{ZZ}(\pi f_{ZZ}t)$.  Thus an entangling
$R_{ZZ}(\pi/2)$ gate is obtained in a time
\begin{equation}
    \tau_{ZZ}
    =
    \frac{1}{2|f_{ZZ}|}.
    \label{eq:tau_ZZ}
\end{equation}
The sign of $f_{ZZ}$ only determines the direction of the $ZZ$ rotation and
can be compensated by single-qubit $z$ rotations.  The resulting operation is
locally equivalent to a controlled-$Z$ gate, and a CNOT is obtained by
sandwiching the controlled-$Z$ with Hadamard gates on the target qubit.

At the symmetry point, the static dipole vanishes, but the spin states see detunings $\pm \delta \varepsilon^{||}_q$ such that $|\chi_{z,q}|$ is maximal and acquire opposite charge displacements $\pm \delta z_q$. Because $\chi_{z,q}$ is even in $\varepsilon_q$, $f_{ZZ}$ is therefore stationary in $\varepsilon_q$, but the qubit frequencies are not (Sec. IV).
\subsection{Full spin-charge model and validity}
Importantly, we want the logical spin states to remain adiabatically connected to the lowest charge branch of each DQD. We therefore also retain the charge pseudospin of both DQDs and diagonalize the full 16-state Hamiltonian (full spin-charge model). This can be represented as
\begin{equation}
    H_{\text{full}} = H_e \otimes I_h + I_e \otimes H_h + K \tau^{(e)}_{z}\tau^{(h)}_z, \ K = \eta_{\text{scr}}K^{(0)},
    \label{eq:full_16_state_Hamiltonian}
\end{equation}
where $K$ is the interaction energy of the two charge dipoles. Projecting the above equation on the lowest orbital subspace of each DQD reproduces Eq.~\eqref{eq:dipolar_frequency_symmetry} and Eq.~\eqref{eq:dipolar_screened_frequency}. At $13$ GHz, $K/2t_c \approx 0.31$, so the charge states of the two DQDs are strongly hybridized. This indicates that partner-dot transduction is not negligible but will be automatically accounted for in the full spin-charge model. However, the full spin-charge model still yields $f_{ZZ} \approx 21$ MHz. At the reference operating point, the lowest charge excitation within the retained orbital manifold lies approximately $19.11$ GHz above the ground state while the minimum logical-to-nonlogical separation in the spin-charge manifold is about $9.71$ GHz (Table S1). Thus, since these energy scales are not significantly larger than the tunnel couplings, the charge dynamics are treated nonperturbatively in the full Hamiltonian. The truncation to two charge states per charge carrier assumes that excluded valley and higher-orbital states remain sufficiently detuned and weakly coupled throughout the gate operation.

We define the logical basis as the four eigenstates of Eq.~\eqref{eq:full_16_state_Hamiltonian} with the largest overlap with the product states $\ket{j} \in \{\ket{0}_e\ket{0}_h,...,\ket{1}_e\ket{1}_h \}$ of the lowest orbitals, and necessitate $P^{\text{min}}_{\text{prod}} = \min_{j} \big |\bra{j}\ket{\psi_j} \big |^2 \geq 0.95$. For $t_{c,e} = t_{c,h} = t_c$ this holds for $t_c/h \geq 9$ GHz. This model is nonperturbative within the spin-charge manifold; valley states, higher orbitals beyond the two-level charge pseudospin, charge relaxation, electrical cross-capacitance, correlated charge sources, and a full multiband hole description are not accounted for. The justification for the truncated Hilbert space requires that valley states and higher orbital excitations discarded from the model remain sufficiently inaccessible from the relevant spin-charge states, with negligible coupling through the applied controls and noise. We therefore assume that the excitation energies are large compared with the relevant control energy scales and that no near-resonant spin-valley or higher-orbital transitions occur during the gate. The reported leakage represents population transferred outside of the four-dimensional logical subspace into the twelve nonlogical states retained in the full spin-charge Hamiltonian, but leakage into excluded valley and higher-orbital states is not included.
For driven control we monitor the nonlogical gap over the pulse bandwidth and the electron-hole Larmor separation over the Rabi frequencies using a fivefold separation. For example, at the reference, $|f_e - f_h| = 1.70$ GHz is about ten times the larger Rabi frequency.
\begin{figure*}[t!]
    \centering
    \includegraphics[
        width=0.8\textwidth
    ]{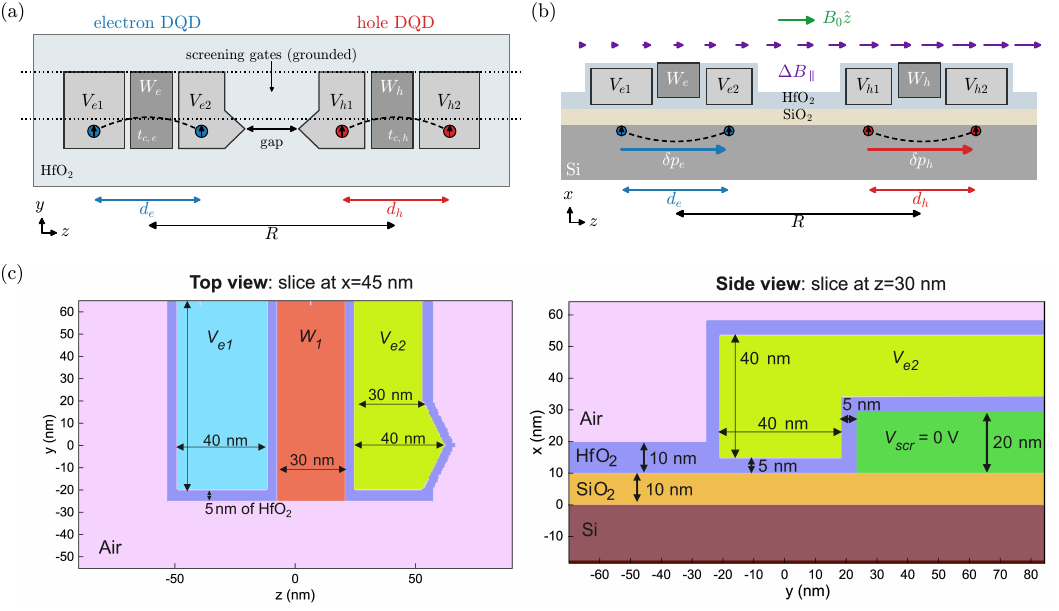}

    \caption{
        Ambipolar SiMOS double quantum dot (DQD) device for
        spin-dipole-coupled electron and hole qubits.
        (a) Top-down geometry of the electron (blue) and hole
        (red) DQDs, with inter-DQD separation $R$, interdot separations within each DQD $d_e$ and $d_h$, and tunnel couplings
        $t_{c,e}$ and $t_{c,h}$.
        (b) Cross-section through the gate stack showing the
        magnetic-field gradient and spin-conditioned dipoles
        $\delta p_e$ and $\delta p_h$.
        (c) Si/SiO$_2$/HfO$_2$ geometry used in the nextnano++
        simulation \cite{Birner2007Nextnano}; the hole device
        is mirror-symmetric.
    }
    \label{fig:device_geometry}
\end{figure*}
\section{Device geometry and electrostatic coupling}
\label{sec:device}

\subsection{Device geometry}
\label{sec:device_geometry}
We investigate theoretically and numerically
an ambipolar device with two DQDs in Si/SiO${}_2$ shown in Fig. \ref{fig:device_geometry}. The material stack mimics the realistic fabrication order. 
Electrons and holes are controlled by a series of aluminum finger gates, isolated from each other and a shared screening gate with thin layers of ALD HfO$_2$. The region of each polarity contains two plunger gates $V_{e/h,1/2}$ which jointly accumulate one electron or one hole, and the tunnel gates $W_{e/h,1/2}$ that control the delocalization strengths. 
The inner plunger gates have tips pointing towards the region of the opposite polarity, to increase the electric dipole moment of each qubit. 

\begin{figure*}[t!]
    \centering
    \includegraphics[
        width=\textwidth,
        trim=0 0 0 0,
        clip
    ]{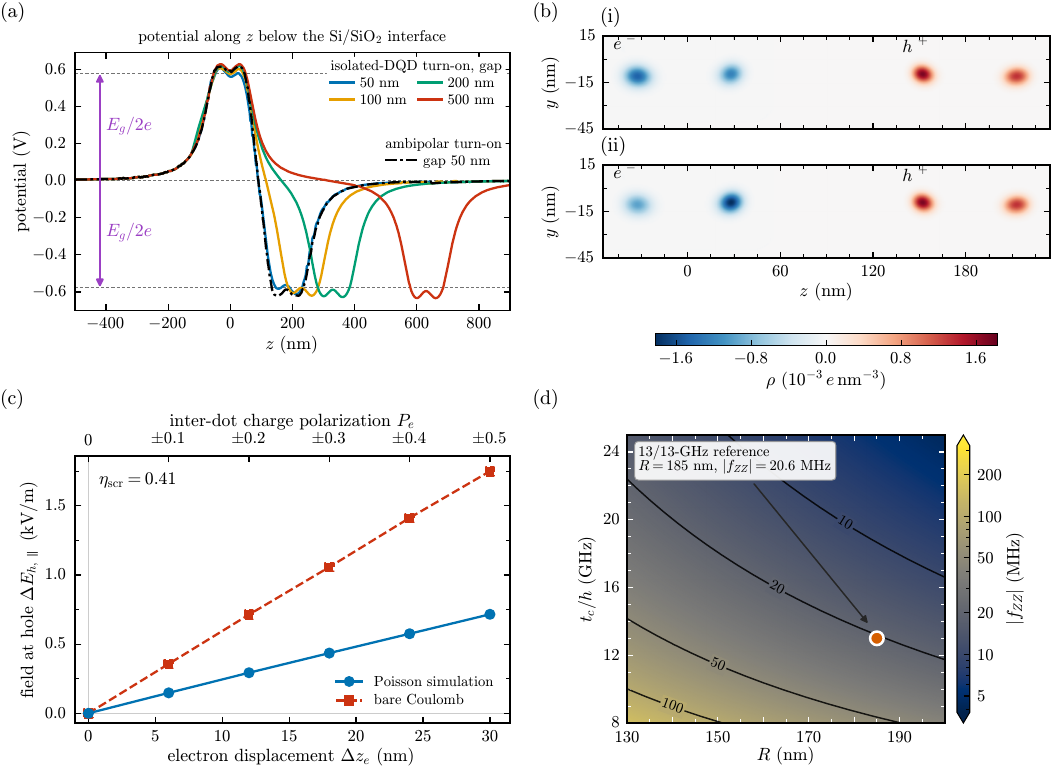}
    \caption{
        Electrostatic realization and dipolar coupling strength of the proposed ambipolar device.
        (a) Electrostatic potential profiles of an ambipolar four-QD device as a function of gap size. Zero potential level is aligned with Fermi level located midgap in Si. In the QD regions, the  potential profile goes above (below) the midgap level $\pm E_g/2e =\pm 0.585$ V to accumulate carriers of the opposite charge. Solid lines correspond to the turn-on voltage configuration of an isolated DQD: $V_{e1}=1.25$ V, $V_{e2}=1.28$ V,  $V_{h1}=-1.295$ V, $V_{h2}=-1.265$  V, and involve no charge accumulation in the QD regions. The dot-dashed line corresponds to $V_{e1}=1.296$ V, $V_{e2}=1.438$ V,  $V_{h1}=-1.4577$ V, $V_{h2}=-1.3137$  V, which populates each electron/hole QD by $(\mp e/2)$ total charge. 
        (b) Charge density in the $y$--$z$ plane at $x=-1.8$ nm below the Si/SiO$_2$ interface for opposite electron polarizations, with the hole distribution shown for reference.
        (c) Screened Poisson-simulated and bare-Coulomb hole-averaged electric field $\Delta E^{(\text{sim},0) }_{h,\parallel}$  as a function of electron displacement $\Delta z_e = \langle z \rangle_e(+P_{\text{pol}, e})-\langle z \rangle_e(-P_{\text{pol}, e})$, where $P_{\text{pol}, e} = \langle \tau^{(e)}_z\rangle$ is the inter-dot charge polarization. The ratio of slopes gives the screening factor $\eta_{\mathrm{scr}}\approx0.41$.
        (d) Fixed-$\eta_{\text{scr}}$ scaling of screened dipolar coupling strength (MHz) as a function of the distance between the dipole centers $R$ (nm) and the tunnel coupling $t_c/h$ (GHz) such that $t_{c,h} = t_{c,e}$. The red dot corresponds to $f_{ZZ} \approx 21$ MHz and indicates an example operating point at $R=185$ nm, $t_c/h = 13$ GHz, $B = 0.2$ T, $\Delta B_{\parallel} = 30$ mT, $\eta_{scr} = 0.41$, and $d_e = d_h = 75$ nm.
    }
    \label{fig:electrostatics}
\end{figure*}

Fig. \ref{fig:device_geometry}(c) shows the geometric parameters chosen for a device simulated in the finite-difference Poisson/Schrodinger-Poisson solver nextnano++ \cite{Birner2007Nextnano}. 
To find the device operating point, we first perform a  simulation of an isolated electron or hole DQD at varied plunger gate voltages (tunnel gate voltages are fixed at $W_{e/h}=\pm 1$ V in all cases). The charge accumulation begins when the positive potential on the electron DQD (the negative potential on the hole DQD) shifts the conduction band edge (the valence band edge) past the Fermi level, defined at Si mid-gap in our simulations, by the energy equal to the particle confinement energy. 
For the device from Fig. \ref{fig:device_geometry}(c), the Schrodinger-Poisson simulation predicts the onset of electron/hole accumulation at $V_{e1}=1.25$ V, $V_{e2}=1.28$ V,  $V_{h1}=-1.295$ V, $V_{h2}=-1.265$  V. Next, we combine the electron and the hole DQDs into one simulation and vary the gap between them at this fixed voltage configuration. 
Fig. \ref{fig:electrostatics}(a) shows four corresponding electric potential profiles in the plane of maximum electron and hole density $1.8$ nm below the Si/SiO${}_2$ interface. The closer the electron and the hole DQDs are brought together, the more the electric field in the gap increases, and the more shallow and skewed each QD profile becomes due to the opposite-sign potential coming from the opposite side of the system. This requires using higher absolute voltage values on all plunger gates for the electron/hole accumulation, which in turn increases the electric fields even further. 
The voltage drop of $\sim 1.2$ V in Si over the smallest investigated value of the gap (50 nm) gives the peak electric field $0.024$ V/nm, which is significantly smaller than the electric field in the SiO${}_2$ layer below the plunger gate: $\sim0.6$ V/ 10 nm = $0.06$ V/nm. Both values, however, are well below the  breakdown field in thermally or ALD-grown SiO${}_2$ $\sim 0.5 -1.5$ V/nm \cite{badila1990breakdown, teramoto2001time, usui2013approaching}.
This indicates that the operation of small-gap ambipolar devices does not lead to high risks of electrostatic breakdown.
We further perform the self-consistent Schrodinger-Poisson simulation for a 50-nm-gap ambipolar device to find the voltage operating point that will compensate for the crosstalk between the DQDs, account for quantum confinement, and screening effects. We find that the total accumulated charge of $(- e/2)$ in each electron QD, and $(+ e/2)$ in each hole QD is achieved at the ``ambipolar turnon'' values of $V_{e1}=1.296$ V, $V_{e2}=1.438$ V,  $V_{h1}=-1.4577$ V, $V_{h2}=-1.3137$  V.

\subsection{Electrostatic screening}
\label{sec:screening}
Here, we present the procedure for calculating the screening coefficient introduced in Eq.~\eqref{eq:dipolar_screened_frequency} of Section ~\ref{sec:dipole_intro} using nextnano++. 
The residual electric fields of the delocalized electron or hole that mediate  the dipolar coupling are orders of magnitude smaller than those produced by gate electrodes. The superposition principle for the Poisson problem with Dirichlet boundary conditions implies that the total potential of an electron/hole system with voltages on the gates (treated as Dirichlet boundaries) is equal to the sum of (1) electric potential coming from the gates only in the absence of charge density in the QDs, and (2) the potential produced by the electron/hole charge density when all gate electrodes are grounded. This enables us to exclude the time-independent static contribution (1) from the screening coefficient calculations by importing the charge density obtained at the ``ambipolar turnon'' voltage configuration as the spatial charge density profile,  and setting all the gates to 0~V. We then impose a small interdot charge polarization on the {electron} DQD only, displacing its centroid by a small amount $\pm \Delta z_e/2$ (about $5 \%$ of the interdot spacing $d_q$ per side). The displacement is implemented by reweighting the imported electron density between the two dots rather than by applying gate voltages, so that all metal gates remain grounded.  An example of this can be seen in Fig. ~\ref{fig:electrostatics}(b). We then perform the Poisson simulation and compute the axial electric field at the hole DQD, averaged over its particle density $\varrho_h(\mathbf{r})/e$:
\begin{equation}
    E^{\pm}_{h, \parallel} = \int \frac{\varrho_h(\mathbf{r}) }{e}E^{\pm}_{\parallel}(\mathbf{r})d^3 r
\end{equation}
Then the simulated screened field change is
\begin{equation}
    \Delta E^{\text{sim}}_{h, \parallel} = E^{+}_{h, \parallel} - E^{-}_{h, \parallel}
    \label{eq:screened_field_change}
\end{equation}
To compute the screening factor, we compare Eq.~\eqref{eq:screened_field_change} to the corresponding theoretical bare point-dipole field corresponding to the simulated centroid change $\Delta z_e = z^{+}_e - z^{-}_e$
\begin{equation}
    \Delta E^{(0)}_{h, \parallel} = \frac{1}{2 \pi \epsilon_{\text{eff}}} \frac{e\Delta z_e}{R^3}
    \label{eq:free_space_field}
\end{equation}
where $\epsilon_{\text{eff}} \approx 7.8\epsilon_0$ is the effective permittivity of the Si/SiO$_2$ interface region at mK temperature. Thus, define
\begin{equation}
    \eta_{\text{scr}} = \frac{\Delta E^{(\text{sim})}_{h, \parallel}}{\Delta E^{(0)}_{h, \parallel}}
    \label{eq:screening_factor}
\end{equation}
as the screening coefficient such that $0 < \eta_{\text{scr}} < 1$.

Applying the screening factor in Eq.~\eqref{eq:screening_factor} to the point-dipole interaction assumes that the field response and the interaction energy are reduced by approximately the same factor. The finite extent of the DQDs and spatial variation of the screened field can introduce corrections to this correspondence. We therefore treat $\eta_{\rm scr}$, and the coupling strengths inferred from it, as approximate estimates for the modeled geometry. 
We also note the inherent symmetry of this procedure: the converse should also be true, where we displace the hole and read the field at the electron. The latter serves as one sanity check for this procedure.

Using $d_q = 75$ nm and $R = 185$ nm (corresponding to a 50-nm gap), we compute $\eta_{scr} \approx 0.41$ (Fig. ~\ref{fig:electrostatics}(c)). This result can be explained by the symmetry of the metal electrodes below the gates, which should cancel roughly half of the bare field. To corroborate this value, we reconfigure the chosen geometry in nextnano++ without the metallic gates and dielectric interfaces, leaving behind bare silicon. We do this to calibrate the simulation results against other simulation results to avoid incommensurable comparisons. After recalculating $\eta_{scr}$, we find $\eta_{scr} \approx 1$, which is the bare field. Moreover, as another check, we take the default geometry and introduce a grounded metal electrode in between both DQDs. As expected, we find that the screening factor is reduced from $0.41$ to $0.34$ due to additional screening of the metal electrode.
\subsection{Coupling strength and control requirements}
\label{sec:size_dipole}
Fig. ~\ref{fig:electrostatics}(d) shows $|f_{ZZ}|$ from Eq.~\eqref{eq:dipolar_frequency_symmetry} and Eq.~\eqref{eq:dipolar_screened_frequency} for $130 \leq R \leq 200$ nm and $t_{c,e}/h = t_{c,h}/h$ between $8$ and $24$ GHz, with $\eta_{\text{scr}}=  0.41$ held fixed for $R = 185$ nm. For the modeled device, we predict $|f_{ZZ}| = 20.6$ MHz. This corresponds to an ideal gate time of approximately $\tau_{ZZ} \approx 24.3$ ns.
The magnetic field gradients satisfy three requirements: longitudinal detuning shifts large enough for $f_{ZZ} \approx 20$ MHz at $13$ GHz, transverse shifts large enough for $\pi$ rotations within $T_p = 8$ ns at drive amplitudes below $35 \text{ }\mu eV$, and an electron-hole Larmor separation of $|f_e - f_h| = 1.70$ GHz, roughly ten times the larger Rabi frequency (introduced formally in Section IV). 
We take target magnetic gradients of $0.4$ mT/nm (longitudinal) and $0.70$ mT/nm (transverse) along the DQD axis. Although the transverse gradient lies within the range, the longitudinal one lies above it \cite{Neyens2024, Klemt2023, Aldeghi2025, Park2025}. A larger longitudinal gradient means a stronger dipolar coupling but also larger shifts in the qubit frequencies. While this enables frequency differentiation, it also enables more electrical response, acting as a decoherence source. We did not design a micromagnet and note that these values are required for the device.

\subsection{Experimental signature: state-dependent EDSR}
\label{sec:edsr}
The dipolar interaction can be probed experimentally through state-conditional EDSR. A transverse Zeeman gradient across the electron DQD couples to an applied AC electric field as an effective transverse Zeeman drive, generating coherent spin rotations \cite{Golovach2006EDSR, PioroLadriere2008}. When the dipolar coupling is active, the electron's Larmor frequency shifts conditionally on the hole spin state, splitting the EDSR resonance into two peaks separated by $\Delta f_{\text{EDSR}} = |f_{ZZ}|$; the converse is also true (see Sec.~\ref{sec:edsr_derivation} of the Supplemental Material). Similar state-conditioned spectroscopic shifts have been employed as signatures of inter-qubit coupling in singlet-triplet \cite{Shulman2012}, spin-photon \cite{Borjans2020, Samkharadze2018}, and microwave-mediated \cite{Borjans2020} architectures.

\begin{figure}[t!]
    \centering
    \includegraphics[width=0.96\linewidth]{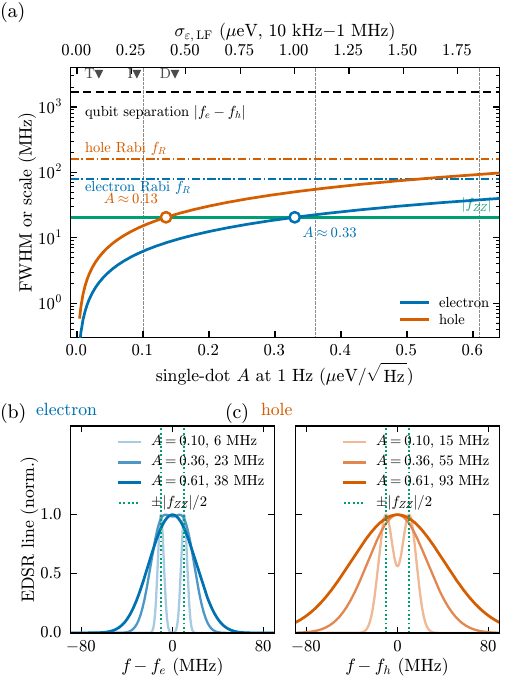}
    \caption{Predicted Gaussian EDSR linewidth under $1/f$ noise at the $t_{c,e}/h=t_{c,h}/h=13$ GHz device. (a) Linewidth (FWHM) of the electron and hole EDSR lines vs single dot noise amplitude $A$ at $1$ Hz (top axis: corresponding detuning RMS $\sigma_{\varepsilon,\mathrm{LF}}$). Noise is integrated over the band 1~Hz--1~MHz. The conditional splitting $|f_{ZZ}|$, electron-hole separation $|f_e - f_h|$, and control Rabi-frequency scales are shown for reference. Triangles mark the noise regimes T, I and D for tunnel-dominated, intermediate, and detuning-dominated. (b,c) Simulated conditional EDSR spectra for the electron and hole, respectively, at representative values of $A$, plotted vs detuning from the uncoupled qubit frequency.} 
    \label{fig:edsr_linewidth}
\end{figure}

Resolving the splitting requires that the quasistatic EDSR linewidth, FWHM $= 2 \sqrt{2 \ln 2}\sigma_f$, remains smaller than $|f_{ZZ}|$. This will hold for specific noise requirements. However, coherent oscillations are not necessary to detect the splitting insofar as the resonances remain spectrally distinguishable. Such an experiment would provide a direct spectroscopic signature of the predicted interaction, provided alternative sources of conditional frequency shifts are excluded. One way to do this would be to measure the susceptibilities defined in Eq.~\eqref{eq:susceptibilities} and cross-validate with the measured shift $\Delta f_{\text{EDSR}}$. Figure ~\ref{fig:edsr_linewidth}(a) shows the predicted quasistatic EDSR linewidth calculated from the integrated qubit frequency noise over the quasistatic bandwidth as a function of the single-dot noise amplitude $A$ at $1$ Hz for the electron and hole. Figures ~\ref{fig:edsr_linewidth}(b) and (c) show the corresponding conditional spectra. Evidently, the electron remains resolvable up to a higher noise amplitude than the hole, making the electron transition the more favorable probe of the interaction. Note that these findings should remain a model resolvability estimate, not a guaranteed experimental linewidth.
\section{Two-qubit $R_{ZZ}(\pi/2)$ gate performance under charge noise}
\label{sec:noise}
Electrostatic potential fluctuations nearby spin qubits, also known as \textit{charge noise}, are responsible for gate errors and spin dephasing \cite{Burkard2023, Culcer2009}. In SiMOS devices, $P_b$ centers close to the interface act as charge traps that will stochastically capture charge carriers and then re-emit them \cite{Bermeister2014, Culcer2009, Kha2024}. Moreover, voltage fluctuations can propagate through the control gates, causing random electric fields at the location of the spins. Charge noise spectra in semiconductor quantum dots are commonly described over measured frequency bands by $S(f) \propto f^{-\alpha}$, with reported $\alpha$ varying between devices. In many experiments, $0 < \alpha \lesssim 2$ \cite{Connors2022, Struck2020, Petit2018, Freeman2016, Spence2023, Kuhlmann2013, Chan2018, Jock2022}.

While there have been efforts to directly mitigate charge noise and better diagnose charge noise mechanisms in devices, charge noise remains a dominant decoherence mechanism. In this section, we consider small fluctuations in the detuning $\Delta \varepsilon_q$ and in the tunnel coupling $\Delta t_{c,q}$ of each DQD as independent stationary Gaussian processes about the operating point with one-sided spectra
\begin{equation}
\begin{aligned}
    S_t(f) &= \frac{B_t}{f^{\alpha}}, \ f>0,\\
    S_{\varepsilon}(f) &= B_{\varepsilon}\begin{cases}
   f^{-\alpha} & \text{if } f \leq f_{\text{roll}}\\
    f_{\text{roll}}\left (f \right )^{-\alpha-1} & \text{if } f>f_{\text{roll}},
    \end{cases}
\end{aligned}
\end{equation}
and normalize $B_n$ by fixing the integrated band variance over the reference $f^{\text{ref}}_{\text{min}} \leq f \leq f^{\text{ref}}_{\text{max}}$ with $f^{\text{ref}}_{\text{min}} = 1/T_{\text{ref}}$. The amplitudes are fixed by the RMS over $f^{\text{ref}}_{\text{min}} = 10$ kHz and $f^{\text{ref}}_{\text{max}} = 1$ MHz, $\sigma_{n, \text{LF}}$, which normalizes the spectra \cite{Freeman2016}. We take $\sigma_{t, \text{LF}} = 0.365 \text{ }\mu$eV and vary $\rho_{\text{amp}} = \sigma_{\varepsilon, \text{LF}}/\sigma_{t, \text{LF}}$. 
In this analysis, we consider the regime $\alpha \in \{0.7, 1.0, 1.3\}$, together with two $1/f$ models having a high-frequency roll-off at $f_{\text{roll}} = 1$ and $0.2$ MHz. Importantly, the predicted gate infidelities are conditional on the charge-noise spectrum here and device-specific characterization.
\subsection{Noise channels at the symmetry point}
The coupling depends on the four control parameters $(\varepsilon_e,\varepsilon_h,t_{c,e},t_{c,h})$ through Eqs.~\eqref{eq:centroid_susceptibility} and Eq.~\eqref{eq:dipolar_screened_frequency}. Expanding about the symmetric operating point $\bar\varepsilon_e=\bar\varepsilon_h=0$ at fixed $\bar t_{c,q}$ and defining $f_0\equiv f_{ZZ}(0,0,\bar t_{c,e},\bar t_{c,h})$, the leading fractional change is
\begin{equation}
    \frac{\delta f_{ZZ}}{f_0}\simeq
    -\frac{\Delta t_{c,e}}{\bar t_{c,e}}
    -\frac{\Delta t_{c,h}}{\bar t_{c,h}}
    -\frac{3}{8}\left[\Big(\frac{\Delta\varepsilon_e}{\bar t_{c,e}}\Big)^2
    +\Big(\frac{\Delta\varepsilon_h}{\bar t_{c,h}}\Big)^2\right],
    \label{eq:fzz-sweet}
\end{equation}
under the weak-interaction approximation to leading order in each noise channel. At the symmetry point, the coupling error is first-order sensitive to tunnel coupling but first-order insensitive to detuning errors at the symmetry point. This follows from the vanishing slope of $\chi_{z,q}(\varepsilon_q)$ at $\varepsilon_q=0$ due to its even nature. Because the orbital Hamiltonian is invariant under charge-inversion, the orbital ground state is invariant under parity. It follows that the dipolar coupling satisfies $f_{ZZ}(-\varepsilon_e, -\varepsilon_h) = f_{ZZ}(\varepsilon_e, \varepsilon_h)$. Hence, insofar as the eigenenergy is differentiable, the coupling is invariant at the sweet spot. Such regimes have been proposed for detuning-induced exchange noise \cite{Reed2016}. However, this does not mean that detuning noise is generally harmless. As we will see, it contributes at first order to the single-qubit Zeeman frequency and therefore directly to inhomogeneous dephasing. For the model used to explain the mechanism, we treat detuning and tunnel coupling noise below $1/\tau_{ZZ}$ as static during a single gate but vary between measurements. We test these assumptions in Sec.~\ref{sec:noise_model_details} of the Supplementary via exact static Gaussian averages below $1/T_g$ together with propagated high-frequency noise. 
We assume that the control parameters are independent Gaussian random variables $(\xi_{\varepsilon,e}(t), \xi_{\varepsilon,h}(t), \xi_{t,e}(t), \xi_{t,h}(t))$ with no cross-PSD between them and with rms widths $\sigma_{\varepsilon, q}$ and $\sigma_{t_{c,q}}$. 

The corresponding quasistatic phase error is
\begin{equation}
    \delta \phi_{qs} \simeq \pi \frac{\delta f^{qs}_{zz}}{f_0},
    \label{eq:phi-var}
\end{equation}
Any constant offset in the parameters is treated as part of the calibrated operating point, so only the random fluctuations contribute to the remaining error. In other words, after calibration, $\tilde{\phi}_{\text{qs}} = \delta \phi_{\text{qs}} - \langle \delta \phi_{\text{qs}}  \rangle$ such that $\langle \tilde{\phi}_{\text{qs}}\rangle = 0$. Consequently, the residual shot-to-shot phase variance in the weak-interaction limit is
\begin{equation}
    \begin{aligned}
    V_{ZZ}
    &= \operatorname{Var}(\delta\phi_{\rm qs})\\
    &\simeq \pi^2\Bigg[
        \frac{\sigma_{t,e}^2}{\bar t_{c,e}^2}
        + \frac{\sigma_{t,h}^2}{\bar t_{c,h}^2}\\
    &\qquad + \frac{9}{32}\left(
            \frac{\sigma_{\varepsilon,e}^4}{\bar t_{c,e}^4}
            + \frac{\sigma_{\varepsilon,h}^4}{\bar t_{c,h}^4}
        \right)
    \Bigg].
    \end{aligned}
    \label{eq:phi-quasistatic-var}
\end{equation}
Therefore, the coherence is \cite{Ithier2005}
\begin{equation}
\begin{aligned}
    \langle e^{-i \tilde{\phi}_{\text{qs}}} \rangle &\approx 1 - \frac{1}{2}\text{Var}(\delta \phi_{\text{qs}})
\end{aligned}
\end{equation}
Note that the detuning-induced phase is non-Gaussian, but we only use the leading contribution and omit higher cumulants. While the sweet spot is advantageous, the conditional phase is still first-order sensitive to tunnel coupling noise and therefore demands a more direct mitigation strategy. Because $\tau_{ZZ} \propto t_{c,e}t_{c,h}$ while $V_{ZZ}$ scales as $t^{-2}_{c,q}$, an optimum must exist. This motivates an optimization that balances shorter gate times ($\tau_{ZZ} \propto t_{c,e}t_{c,h}$) against reduced dephasing.

The gate performance suffers from both coherent miscalibration from charge-noise-induced fluctuation in $f_{ZZ}$, captured by Eq.~\eqref{eq:phi-var}, and decoherence accumulated over the gate duration $\tau_{ZZ}$ with inhomogeneous dephasing time $T^*_{2,q}$ for both the hole and the electron. In the quasistatic Gaussian limit, the variance of a noisy control parameter $n_q$ is
\begin{equation}
\begin{aligned}
    \sigma^2_{n,q} = \int^{f_{\text{max}}}_{f_{\text{min}}} S_{n,q}(f)df,
\end{aligned}
\end{equation}
such that $f>0$, where $n \in \{\varepsilon, t \}$ and $S_{n,q}$ is the power spectral density for $n_q$. The single qubit frequency fluctuates as $\delta f_q \simeq \left (\partial f_q/\partial n_q \right ) \delta n_q$ and under the same assumptions and the quasistatic estimate, the single-qubit inhomogeneous dephasing time is given by \cite{Ithier2005, Wuetz2023}
\begin{equation}
\begin{aligned}
T^{*,q}_2 &= \frac{h}{\sqrt{2}\pi  \sigma_{E^{(n)}_{Z,q}}},
\label{eq:eff_T2}
\end{aligned}
\end{equation}
where $\sigma^2_{E^{(n)}_{Z,q}} = \left ( \partial E_{Z,q}/\partial n\right )^2\sigma^2_{n,q}$. We assume $B_{n,e} = B_{n,h}$ with equal spectral powers $\alpha$ and ignore correlations between noise sources. We set the cutoffs $f_{\text{min}} = 1/T_{\text{ref}}$ and $f_{\text{max}} = 1/\tau_{ZZ}$. Integrating the power spectral density over these bands, we get
\begin{equation}
    \sigma^2_{n,q} = B_{n,q} \beta = B_{n,q}\begin{cases}
    \frac{\tau^{\alpha-1}_{ZZ} - T^{\alpha-1}_{\text{ref}}}{1 - \alpha} & \text{if } \alpha \neq 1\\
    \ln \left (\frac{T_{\text{ref}}}{\tau_{ZZ}} \right ) & \text{if } \alpha = 1,
    \end{cases}
    \label{eq:beta_condition}
\end{equation}
Wuetz et al. find that both the noise amplitude and the spectral exponent $\alpha$ have a significant influence on the dephasing time while the low and high-frequency cutoffs matter less \cite{Wuetz2023} in Si/SiGe. Thus, we stipulate that the noise power amplitude $B_{n,q}$ satisfies the following condition: the variance $\sigma^2_{n,q}$ stays constant over the reference band $f^{\text{ref}}_{\text{min}}$ to $f^{\text{ref}}_{\text{max}}$ for all $\alpha$. This way we are directly isolating how $\alpha$ changes the variance $\sigma^2_{n,q}$ for the experimental band $[1/T_{\text{ref}}, 1/\tau_{ZZ}]$, which is the quasistatic limit under our model. 

While the coupling is first-order insensitive to detuning, we saw in Section II that the own-dot sensitivity is 
$D_{qq}=\partial f_q/\partial \varepsilon_q \simeq -\delta \varepsilon^{\parallel}_q/2t_{c,q}h$
because the longitudinal spin-charge mixing makes the local qubit frequency charge sensitive. Moreover, the interaction generates cross-sensitivities $D_{q \bar q}$ through Eq.~\eqref{eq:susceptibilities}. Full spin-charge simulations verify these relations over the operating region (Supplement). The reason why we do not have $D_{t_{q}}$ is because the first-order sensitivity of the qubit frequency to tunnel-coupling fluctuations vanishes at the operating point in the longitudinal model. Thus, tunnel coupling fluctuations do not generate first-order local $Z$ dephasing channels. At the same time, tunnel fluctuations impact the conditional interaction at first order and are included separately in the quasistatic $ZZ$ phase error.

To quantify the local dephasing expected at the operating point, we compute the inhomogeneous dephasing time from the detuning sensitivity of each qubit. For the reference device, $t_{c,e}/h = t_{c,h}/h = 13$ GHz, we consider the intermediate noise regime with $\sigma_{\varepsilon, \mathrm{LF}}=0.275~\mu\mathrm{eV}$ and $\sigma_{t, \mathrm{LF}}=0.375 ~\mu\mathrm{eV}$, normalized over $10$ kHz-$1$ MHz. For independent power-law noise spectra integrated from $10$ khZ to $8$ GHz, we obtain
\begin{equation}
\begin{aligned}
T_{2,e}^{}&=(129,147,156)~\mathrm{ns},\
T_{2,h}^{}&=(43.6,55.4,62.1)~\mathrm{ns},
\label{eq:T2_vals}
\end{aligned}
\end{equation}
for $\alpha = (0.7, 1.0, 1.3)$, respectively. The resulting $T^{*}_{2,q}$ for different values of $t_{c,q}$ and $\alpha$ can be seen in  Fig. ~\ref{fig:refocused_gate}(a) using the Ramsey integral. The longitudinal spin-electric susceptibility responsible for the dipolar interaction also exposes both qubits to first-order detuning noise. In particular, the hole dephasing time is only approximately $1.4-2.0$ times the calibrated gate duration, motivating simultaneous refocusing of both qubits to suppress local dephasing while preserving the desired ($ZZ$) interaction. 

\subsection{Refocusing and finite-control noise filtering}
 Dynamical decoupling via refocusing suppresses low-frequency single-qubit dephasing responsible for the short $T^{*}_2$ while leaving the engineered $ZZ$ interaction largely unaffected in the interaction frame. In this proposed architecture, electric dipole spin resonance (EDSR) is needed to perform $\pi$ pulses on the electron and the hole separately.
\begin{figure*}[t!]
    \centering
    \includegraphics[
        width=0.9\textwidth
    ]{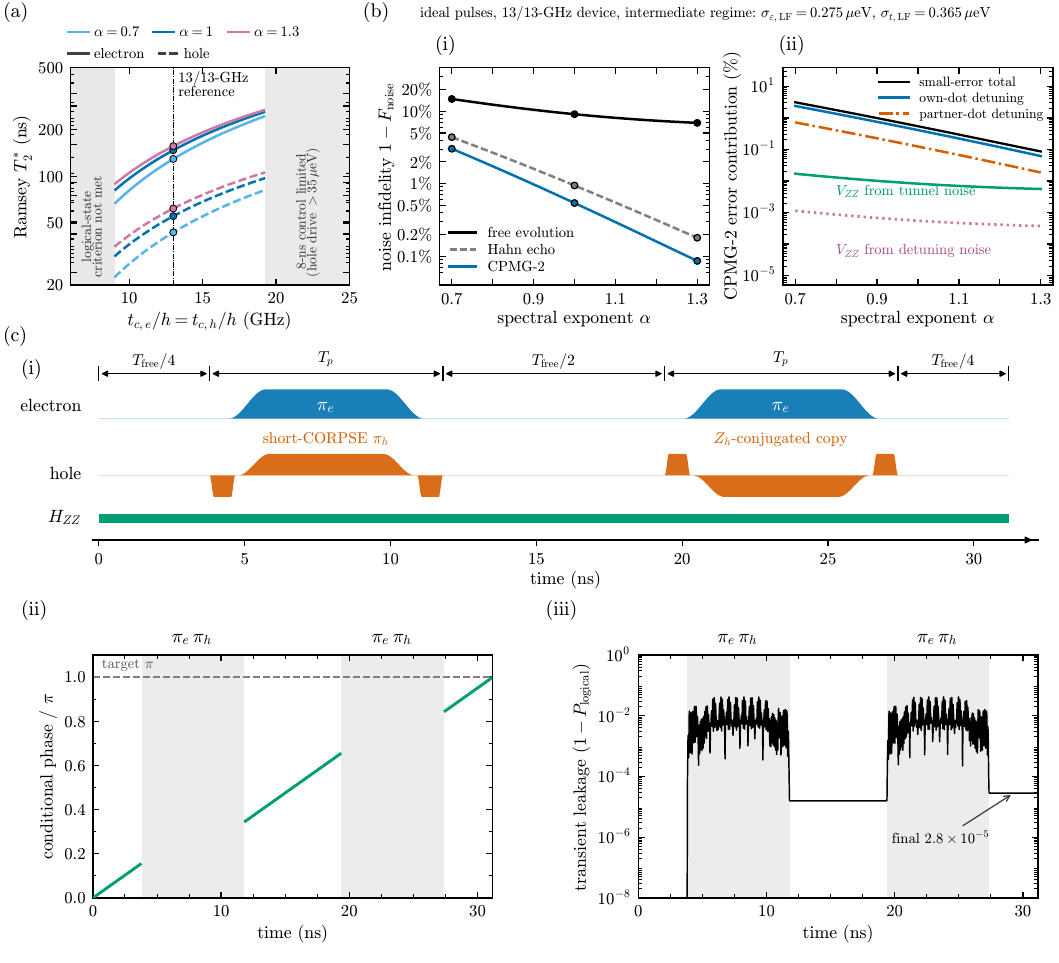}
    \caption{
        Refocusing motivation and calibrated finite pulse implementation of the always-on
        dipolar $R_{ZZ}(\pi/2)$ gate.
        (a) Ramsey $T_{2,q}^{*}$ versus symmetric tunnel coupling
        $t_{c,e}/h=t_{c,h}/h$ for the electron (solid) and hole (dashed), for
        spectral exponents $\alpha=0.7$, $1$, and $1.3$ over the duration of the gate.
        The shaded regions indicate, respectively, breakdown of the logical-code
        overlap criterion and violation of the 8-ns control constraint; the
        dash-dotted line marks the $t_{c,e}/h=t_{c,h}/h=13$-GHz reference device.
        (b) Reduced-model motivation for CPMG-2 at the reference point.
        (i) Analytic perturbative prediction of noise infidelity for free evolution, Hahn echo, and CPMG-2.
        (ii) Decomposition of the CPMG-2 noise contribution into own-dot detuning,
        partner-dot detuning, and smaller $V_{ZZ}$ fluctuations ($\%$).
        (c) Exact finite-pulse CPMG-2 gate at
        $(t_{c,e}/h,t_{c,h}/h)=(13,13)\,\mathrm{GHz}$.
        (i) Pulse sequence, including electron $\pi$ pulses, the hole
        short-CORPSE pulse and its $Z_h$-conjugated copy, with the $ZZ$
        interaction left on.
        (ii) Conditional phase accumulation extracted from logical transition amplitudes of noiseless propagation shown during free-evolution windows.
        (iii) Leakage over the gate duration.
    }
    \label{fig:refocused_gate}
\end{figure*}
For EDSR, the electron requires a transverse micromagnet gradient. Thus, we redefine the Hamiltonian as follows
\begin{equation}
\begin{aligned}
H_{\text{loc}}
&= \sum_{q\in\{e,h\}}
\Bigg[
    \frac{\varepsilon_q}{2}\tau_z^{(q)}
    + t_{c,q}\tau_x^{(q)}\\
&\qquad
    + \frac{E_{Z,q}}{2}\sigma_z^{(q)}
    + \frac{\delta\varepsilon^{\parallel}_q}{2}
    \tau_z^{(q)}\sigma_z^{(q)}\\
&\qquad
    + \frac{\delta\varepsilon^{\perp}_q}{2}
    \tau_z^{(q)}\sigma_x^{(q)}
\Bigg],
\end{aligned}
\label{eq:full_hamiltonian2}
\end{equation}
where $\delta \varepsilon^{\perp}_e = g_e\mu_B\Delta B_{\perp, e}/2 = 3.03 ~\mu$eV and $\delta \varepsilon^{\perp}_h = 2|\delta \mathbf{h}_{\perp}| = 5.62 ~\mu$eV. Importantly, the additional transverse spin-charge mixing term does leave a small residual first-order detuning sensitivity in the full model, but this is negligible.

The refocusing sequence suppresses slowly varying local-$Z$ errors, but finite pulse control also causes the detuning and tunnel coupling noise operators to rotate in the interaction frame during each pulse, creating leakage. As a result, the gate samples detuning noise over a finite frequency band rather than only through its quasistatic variance. We describe this using generalized filter functions for arbitrary finite control. In the interaction frame for spin only, the applied control pulse can be written as \cite{KhodjastehViola}
\begin{equation}
\frac{\widetilde H_\varepsilon(t)}{h}
=\frac12\sum_{r=e,h}\xi_{\varepsilon,r}(t)
\sum_{q=e,h}D_{qr}
\sum_{a=x,y,z}y_{q,a}(t)\sigma_a^{(q)},
\end{equation}
where $y_{q,a}$ describes the rotation of the local noise operator under the applied control.

The finite control filter amplitudes are
\begin{equation}
\mathcal P_q(f)=\sum_{a=x,y,z}|Y_{q,a}(f)|^2,\
Y_{q,a}(f)=\int_0^{T_g}y_{q,a}(t)e^{i2\pi ft}dt.
\end{equation}
Moreover, to leading order for independent, stationary Gaussian detuning sources with one-sided spectra $S_{\varepsilon,r}(f)$, the local-dephasing exponents are \cite{Green2013, Cywinski2008, Ithier2005}
\begin{equation}
\chi^{\text{deph}}_q=2\pi^2\sum_{r=e,h}D_{qr}^2
\int_0^\infty S_{\varepsilon,r}(f)\mathcal P_q(f)df,
\end{equation}
For instantaneous $\pi$ pulses, the detuning perturbation only remains longitudinal:

\begin{equation}
    y_{q,z}(t) = y_{\text{CPMG}}(t) = \pm 1,
\end{equation}
The ideal CPMG-2 describes the low-frequency suppression of the local-Z response while preserving the longitudinal interaction. The own-dot decoherence exponent for CPMG-2 is $\chi^{\text{deph}}_q \propto D^2_{qq}\tau^{\alpha+1}_{ZZ}$, so a longer gate means that the qubit is exposed to more dephasing.

Fig. \ref{fig:refocused_gate}(b.i) shows a comparison of the gate infidelities between free evolution (no refocusing), a single Hahn echo, and CPMG-2 for ideal pulses as a function of the spectral exponent $\alpha$. The ideal CPMG-2 pulse sequence corresponds to the \textit{reduced model}, which will be discussed concretely in Section IV.D. The reason why the infidelity drops significantly with $\alpha$ under refocusing is explained by Fig. \ref{fig:refocused_gate}(b.ii): quasistatic noise is suppressed and
over $90 \%$ of the CPMG-2 error derives from the single-dot and partner-dot detuning noise, which is refocused more strongly with increasing $\alpha$. Additionally, after refocusing, the quasistatic tunnel noise contribution to the $ZZ$ phase error is of order $10^{-4}$ in absolute gate infidelity. We see that the detuning sweet spot manifests itself through its $100$-fold lower contribution towards the total error relative to tunnel coupling noise. Moreover, a steeper spectrum enhances low-frequency noise, which explains the smaller decrease in quasistatic noise with $\alpha$. 

For the complete finite-duration gate, we propagate the full spin-charge Hamiltonian, and the logical states are coupled to one another and to the other nonlogical states.
The decrease of the average gate fidelity caused by this coupling is $I^1_{\text{noise}} = \sum_c \int S_c(f)F_c(f)df$. The coupling of a noise channel to the
spin-charge Hamiltonian is $\kappa_n\xi_n(t)O_c$, where
$(\kappa_{\varepsilon_q},O_{\varepsilon_q})
=(1/2,\tau_z^{(q)})$ and
$(\kappa_{t_{q}},O_{t_{q}})
=(1,\tau_x^{(q)})$. The generalized leakage filter is
$F_c(f)=[5A_c(f)-L_c(f)-T_c(f)]/20$,
where $A_c$ is the squared norm of the frequency-domain
noise response acting on logical inputs, $L_c$ is
the corresponding logical-subspace norm, and $T_c$
is the squared trace of its logical block \cite{Wood2018}.
All three quantities are defined
explicitly in Eq.~\eqref{eq:freq_domain_infidelity} of the Supplemental Material.
\subsection{Finite-pulse implementation of the entangling gate}
If we do not assume fast interaction switching during the refocusing sequence, $ZZ$ remains active during the gate.  We implement simultaneous, smoothly enveloped refocusing
pulses on both qubits. In the resonant interaction frame
description, we define the accumulated rotation angle
during a pulse of duration $T_p$ as
\begin{equation}
\theta_q(t)=2\pi\int_0^t f_{R,q}(t')\,dt'
\end{equation}
Consequently, simultaneous finite rotations generate $ZY$, $YZ$, $YY$ components in the interaction frame in addition to the desired $ZZ$. A solution to this is to have the electron undergo a single smoothly enveloped $\pi$ rotation, and the hole follows a three-segment short-CORPSE \cite{Cummins2000, Cummins2003} pulse trajectory with the same smooth envelope applied to each segment. We change the phase of the second hole pulse to change the sign of the terms odd in the hole transverse component through $P_{2,h} = Z_hP_{1,h}Z_h$, where $P_{1,h}$ is the first hole pulse propagator. Note that the whole time-dependent hole pulse trajectory is conjugated. This preserves the $ZZ$ contribution while canceling $ZY$ and $YY$ terms. We also take advantage of time symmetry of the electron pulse to suppress the corresponding odd electron moment while applying a short-CORPSE trajectory so that the remaining first-order transverse moments vanish \cite{Cummins2000, Cummins2003}:
\begin{equation}
\begin{aligned}
    \int^{T_p}_0 \sin \theta_h(t) dt &= \int^{T_p}_0 \sin \theta_e(t)\cos\theta_h(t)dt = 0
\end{aligned}
\end{equation}
To reduce drive-induced transitions into nonlogical spin-charge states, we apply a sinusoidal-squared turn-on and turn-off envelopes for both qubits. This pulse suppresses high-frequency spectral components of the drive at the cost of increased peak amplitude for fixed pulse duration.
We assign the longer trajectory to the hole because its stronger EDSR coupling supports the $\pi$ rotation within the common pulse window $T_p$. The pulse sequence can be seen schematically in Fig. ~\ref{fig:refocused_gate}(c.i). Introduced in Section IV.D 1, the reduced model motivates this protocol and the full spin-charge calibration certifies it. In the interaction frame, the instantaneous $ZZ$ component is proportional to $\int \cos \theta_e(t)\cos \theta_h(t) dt$, which derives from the first Magnus term. Define the $ZZ$ pulse area as
\begin{equation}
    A_{ZZ} = \frac{1}{T_p}\int^{T_p}_0 \cos \theta_e(t) \cos \theta_h(t) dt.
\end{equation}
For the pulse trajectory used below, our numerical calculations give approximately $A_{ZZ} \simeq 0.602$. Because there are two refocusing windows and the interaction remains on during them, the target $R_{ZZ}(\pi/2)$ condition becomes
\begin{equation}
    T_{\text{free}} + 2A_{ZZ}T_p \approx \tau_{ZZ}
\end{equation}
With $8$-ns pulses the peak Rabi frequencies are $80$ MHz (electron) and $159$ MHz (hole). These numbers come from the EDSR matrix elements evaluated within the full spin-charge Hamiltonian. The actual gate duration is determined by solving the conditional phase in the driven full spin-charge Hamiltonian. The actual total gate duration is
\begin{equation}
    T_g \approx T_{\text{free}} + 2T_p = \tau_{ZZ} + 2(1-A_{ZZ})T_p
\end{equation}
The final gate duration $T_g$ is refined by solving for the target conditional phase $\pi$ in the full spin-charge dynamics; the accumulated conditional phase is shown in Fig. \ref{fig:refocused_gate}(c.ii), along with the leakage in Fig. \ref{fig:refocused_gate}(c.iii). The above equation for $T_g$ yields $T_g \approx 31$ ns at $t_{c,e}/h=t_{c,h}/h=13$ GHz. The details of this procedure are derived in Sec.~\ref{sec:refocusing_design} of the Supplementary Material.

\subsection{Optimization and validation}
We first introduce an instantaneous pulse reduced model with the purpose of identifying the competition between quasistatic conditional phase fluctuations and refocused local dephasing. This model does not account for finite pulse effects, drive constraints, coherent control error, or leakage, and is therefore intended to interpret the optimization rather than predict the fidelity of the realistic, calibrated gate.
\subsubsection{Instantaneous-pulse model}

In  Section IV.A, we identified that the inverse relationship between conditional phase noise and $R_{ZZ}(\pi/2)$ gate time results in an optimum tunnel coupling that balances both terms. In this section, our goal is to motivate the general scaling of the gate time and gate infidelity as a function of the noise environment. The caveat is that the subsequent relations we derive describe the ideal instantaneous pulse optimum and are not expected to determine the final gate parameters for the finite control gate. We call the former the \textit{reduced model}.

We aim to minimize the average gate infidelity of the $ZZ$ gate, as well as the corresponding gate time. For a quantum channel on a $d$-dimensional system the average gate fidelity and the entanglement fidelity are related by $F_{\text{avg}} = (dF_e+1)/(d+1)$ \cite{Nielsen2002}. For single qubit and two-qubit dephasing channels with small dephasing angles, $\delta \phi_e$, $\delta \phi_h$, and $\delta \phi_{qs}$, respectively, the average gate infidelity for the reduced model is \cite{Nielsen2002, Schumacher1996}:
\begin{equation}
    \begin{aligned}
    I^{\text{inst}}_{\text{red}}
    &= 1 - F_{\text{avg}}
   = I_{\text{qs}} + I_{\text{loc}}\\
    &= \frac{1}{20} V_{ZZ}
    + \frac{2}{5}\left(
        \chi^{\text{deph}}_e
        + \chi^{\text{deph}}_h
    \right),
    \end{aligned}
    \label{eq:avg_unitary_infidelity}
\end{equation}
where $I_{\text{qs}} = V_{ZZ}/20$ and $I_{\text{loc}} = 2\left (\chi^{\text{deph}}_e + \chi^{\text{deph}}_h\right )/5$ (see Sec.~\ref{sec:noise_model_details} of Supplementary for derivation). The first term quantifies phase noise induced by fluctuations in the control parameters impacting the dipolar interaction, and the second term represents the single qubit dephasing errors for both the electron and the hole, respectively.
Using notation from Section IV.B, we can also express the local dephasing terms as $I_{\text{loc}} = \mathcal{W}_eD^2_{ee}+\mathcal{W}_hD^2_{hh}$ with control-dependent weights such that \begin{equation}
\begin{aligned}
\mathcal{W}_e&=\frac{4\pi^2}{5}\int_0^\infty dfS_{\varepsilon,e}(f)
\left[\mathcal P_e(f)+
\frac{D_{he}^2}{D_{ee}^2}\mathcal P_h(f)\right],\\
\mathcal{W}_h&=\frac{4\pi^2}{5}\int_0^\infty dfS_{\varepsilon,h}(f)
\left[\mathcal P_h(f)+
\frac{D_{eh}^2}{D_{hh}^2}\mathcal P_e(f)\right],
\end{aligned}
\label{eq:filter_weights}
\end{equation}
which incorporate the noise spectra, CPMG-2 pulse sequence, and qubit frequency susceptibilities.
In Section IV.A, we showed that $V_{ZZ} \propto \sigma^2_t/t^2_{c,q}$ while in Section IV.B, we saw that $\tau_{ZZ} \propto t_{c,e}t_{c,h}$ and $\chi_q \propto (\delta \varepsilon^{||}_q/t_{c,q})^2\tau^{\alpha+1}_{ZZ}$. Weak tunneling increases the quasistatic conditional-phase variance, while stronger coupling weakens $f_{ZZ}$, lengthens the gate, and increases the CPMG-filtered local dephasing accumulated during the interaction. Hence, there exists an optimal tunnel coupling. 

We introduce the cost function
\begin{equation}
    \mathcal{C}[t_{c,e}, t_{c,h}] =  1 - F_{\text{avg}},
    \label{eq:prelim_cost}
\end{equation}
and minimizing it provides an objective function for optimizing $R_{ZZ}(\pi/2)$ gate performance. 
In the instantaneous pulse limit, the optimum follows an analytically tractable competition between quasistatic conditional phase error and CPMG-filtered local dephasing. While the model explains the general scaling, finite pulse duration, EDSR, and coherent leakage modify the physical optimum, which will be discussed in the next section.

Suppose $\mathcal{W}_e$ and $\mathcal{W}_h$ are the detuning-filtered weighted responses of the electron and hole (defined in Eq.~\eqref{eq:filter_weights}), respectively. One can show that if the filtered local detuning noise is minimized subject to a constant coupling strength, then there exists a lower bound on the filtered local-noise cost proportional to $|f_{ZZ}|\sqrt{\mathcal{W}_e \mathcal{W}_h}$, where $\mathcal{W}_q$ are held constant during the allocation. The optimal tunnel coupling satisfies
\begin{equation}
    \frac{t_{c,h}}{t_{c,e}} \simeq \frac{|\delta \varepsilon^{||}_h|}{|\delta \varepsilon^{||}_e|}\sqrt{\frac{\mathcal{W}_h}{\mathcal{W}_e}}, \ \bigg|\frac{D_e}{D_h}\bigg |_{\text{opt}} = \sqrt{\frac{\mathcal{W}_h}{\mathcal{W}_e}}.
    \label{eq:sus_ratios}
\end{equation}
The second expression is a consequence of the heterogeneity of the architecture and says that the optimal architecture allocates more spin-electric susceptibility on the electrically quieter system. In this architecture, we generally expect $t_{c,h} > t_{c,e}$ to be optimal, which is a consequence of the $g$-tensor anisotropy of the hole. Thus, Eq.~\eqref{eq:sus_ratios} provides a physical motivation for asymmetric susceptibilities. Heterogeneous qubits allow one to decide where to put that electrical susceptibility; and as discussed in Section IV.B, dynamical decoupling then reduces its local noise consequences without canceling the interaction. 

We solve condition $\partial \mathcal{C}/\partial \tau_{ZZ} = 0$ for each $\alpha$ and examine the following limits: detuning dominated and tunnel coupling dominated noise, making the analytic solution tractable. Since most experiments find that $\alpha \approx 1$, we examine the perturbation around $\alpha=1$. To do this, we define
\begin{equation}
\begin{aligned}
    \tau_{ZZ} &= T_{\text{ref}}e^{-L},
    \label{eq:tau_closed_form}
\end{aligned}
\end{equation}
where $L = \ln(T_{\text{ref}}/\tau_{ZZ})$. We then examine $L^{*} = L_0 + \delta_n$, where $\delta_n$ is a perturbation away from $\alpha=1$ for $n \in \{\varepsilon, t_c \}$and $L_0$ corresponds to the case where $\alpha=1$. This allows us to calculate the perturbed $\tau_{ZZ}$ for a given noise channel $n$. Thus, we can approximate the tunnel coupling $t^{n}_{c}$ and the corresponding average gate infidelity analytically (see Sec.~\ref{sec:tc_analysis} of Supplementary for analytic details).

The dependence of the optimum on the spectral exponent can be understood without solving
the full optimization. For a fixed-frequency-band normalized $1/f^{\alpha}$ spectrum, the PSD pivots at $f_p = \sqrt{f^{\text{ref}}_lf^{\text{ref}}_h} = 100$ kHz. A filtered noise channel has logarithmic probe frequency $f_{\text{probe}}$, defined by the logarithmic centroid of its $1/f$-weighted filter, such that
\begin{equation}
    \frac{\partial \ln \chi^{\text{deph}}}{\partial \alpha} \bigg |_{\alpha=1}= \ln \left ( f_p/f_{\text{probe}}\right )
\end{equation}
For ideal CPMG-2, $f_{\text{probe}} \simeq 1.07/\tau$, which is what one would expect, as this is the gate band pass frequency (see Sec.~\ref{sec:tc_analysis} of Supplementary for details). Thus increasing $\alpha$ suppresses channels probing above the pivot. The resulting ideal infidelity curves will shift downward towards longer gate times. However, the location of the optimized finite control gate also depends on the pulse duration $T_p$, Rabi frequencies $f_{R,q}$, $\varepsilon^{\text{max}}_{\text{ac}}$, leakage, and other device constraints. Thus, its $\alpha$-dependence is protocol dependent.

As we show in Sec.~\ref{sec:tc_analysis} of the Supplementary, $\delta_n < 0$ $(\delta_n > 0)$ for $\alpha > 1$ $(\alpha < 1)$ for the parameters we consider in this paper. The optimal gate time therefore shifts in opposite directions on either side of $\alpha=1$: increasing $\alpha$ increases the optimal gate time, while decreasing $\alpha$ decreases it. At $\alpha > 1$, increasing $\alpha$ redistributes the fixed total power toward lower frequencies, reducing the noise spectral density in the higher-frequency region sampled by the CPMG filter, so higher optimal tunnel coupling is expected, resulting in a lower expected infidelity. Therefore, we see the tradeoff between infidelity and gate time.
\subsubsection{Finite-pulse optimization and calibration}
In Sec IV.C, we discussed the impact of finite pulses of the gate that rotates the noise operators. Here, we incorporate the actual pulse duration and the consequences of finite control. Instead of $I^{\text{inst}}_{\text{red}}$ we retain $I^{\text{finite}}_{\text{red}}$, which includes the pulse duration and the $ZZ$ conditional phase accumulated during the pulses. The design objective is to minimize $I^{\text{finite}}_{\text{red}}$ over $(t_{c,e}, t_{c,h})$ in the domain $5 \leq t_{c,q}/h \leq 25$ GHz under the strict $16$-dimensional Hilbert space: the four lowest states are logical with product overlap $\geq 0.95$, the predicted $8$-ns drive amplitudes are at most $35 \text{ }\mu$eV, and $T_{\text{free}} > 0$. This procedure is used to select the candidate operating points but does not contain coherent control error nor leakage of the final calibrated gate.

\begin{figure*}[t!]
    \centering
    \includegraphics[
        width=0.9\textwidth
    ]{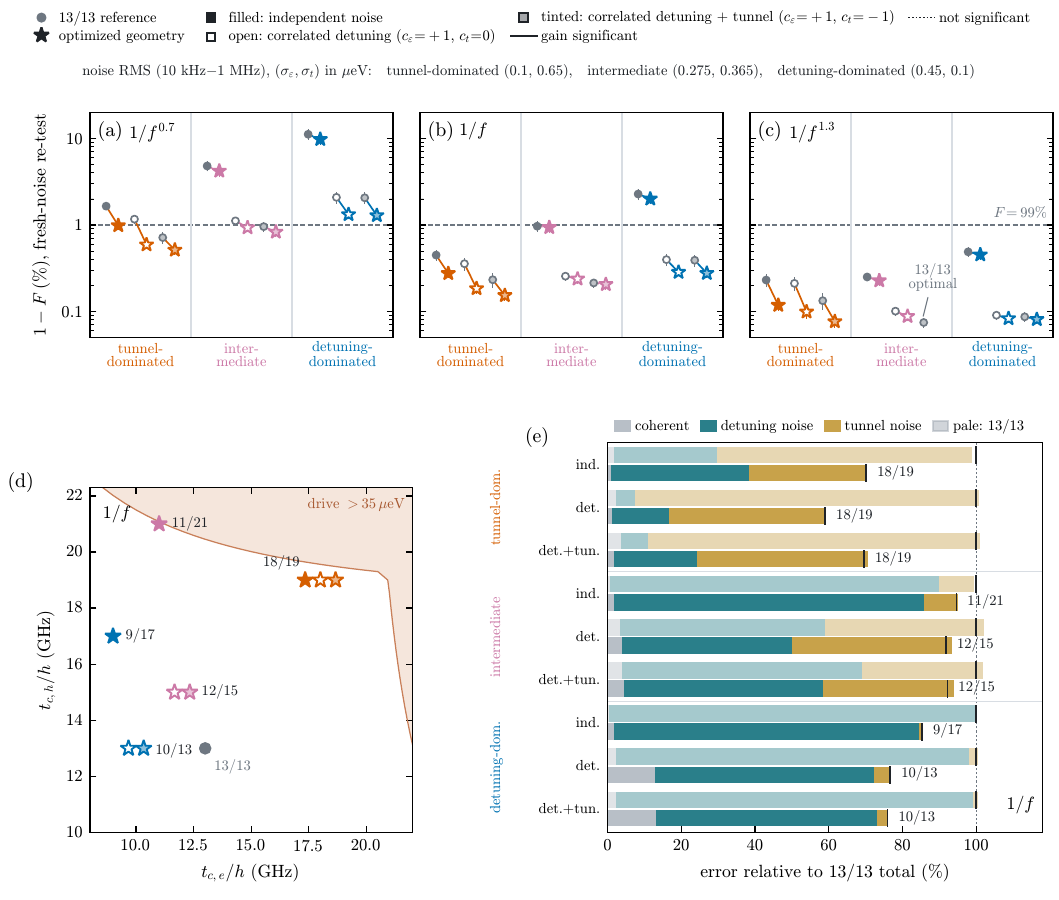}
    \caption{Noise-dependent optimization of the tunnel couplings
$(t_{c,e},t_{c,h})$. Filled, open, and tinted markers
denote independent noise, correlated detuning noise
($c_\varepsilon=+1$, $c_t=0$), and correlated detuning
and tunnel noise ($c_\varepsilon=+1$, $c_t=-1$),
respectively. The noise regimes correspond to
$(\sigma_\varepsilon,\sigma_t)=(0.10,0.65)$,
$(0.275,0.365)$, and $(0.45,0.10)~\mu$eV.
(a)--(c) Infidelity of the $t_{c,e}/h=t_{c,h}/h=13$ GHz reference
(circles) and selected geometries (stars) for
$\alpha=0.7$, 1, and 1.3. Selection from 42 geometries
uses 288 noise realizations, followed by independent
re-evaluation on 192 realizations. 
(d) Selected tunnel couplings for $\alpha=1$.
Shading indicates drive amplitudes exceeding
$35~\mu$eV.
(e) Coherent, detuning, and tunnel-noise contributions
for the reference (pale) and selected geometries,
normalized to the corresponding reference infidelity.
Ticks indicate total infidelity.}
    \label{fig:optima_plots}
\end{figure*}

At each optimal $(t_{c,e}, t_{c,h})$, we solve the driven control problem in the full spin-charge space: the electron and hole drive amplitudes, free evolution interval, and local-$Z$ phases are optimized while enforcing the target conditional phase. The resulting logical block determines the noiseless coherent fidelity $F_{\text{coh}}$, while $P_{\text{leak}} = 1-P_{\text{logical}}$
quantifies the population outside the computational subspace.
For the $t_{c,e}/h=t_{c,h}/h=13$ GHz reference, we obtain $T_g \approx 31.2$ ns, $F_{\text{coh}} \approx 0.99993$, and $P_{\text{leak}} \approx 2.85 \times 10^{-5}$ (see Sec.~\ref{sec:noise_model_details} of Supplementary for calculation). This reference illustrates the calibrated protocol, but the noise-optimized operating point depends on the assumed spectrum. Noise is evaluated only after this calibration is complete. Because finite pulses rotated the detuning and tunnel coupling operators through the spin-charge Hilbert space, the ideal CPMG toggling function is no longer sufficient. We instead construct generalized filter functions discussed in Sec. IV.B from the calibrated finite control pulse trajectory and evaluate the stochastic error relative to the same noiseless result. The resulting optima are shown in Fig \ref{fig:optima_plots}, demonstrating the change of the physical optimum from the reduced model prediction.
Candidates retained from a preliminary screening are evaluated by stochastic simulation of $288$ common noise realizations. The selected gates and the $t_{c,e}/h=t_{c,h}/h=13$ GHz reference are reevaluated on $192$ independent noise realizations to remove selection bias. Improvements over the reference are assessed using paired tests with Holm correction. For the speed-noise analysis, a gate satisfies the $99\%$ target when $(\widehat{\mathcal I}+1.645\mathrm{SE}(\widehat{\mathcal I})\leq0.01$). The statistical procedures are carried out in the Supplementary material. The selected operating points represent the best candidates among those evaluated.

\begin{figure*}[t!]
    \centering
    \includegraphics[
        width=0.9\textwidth
    ]{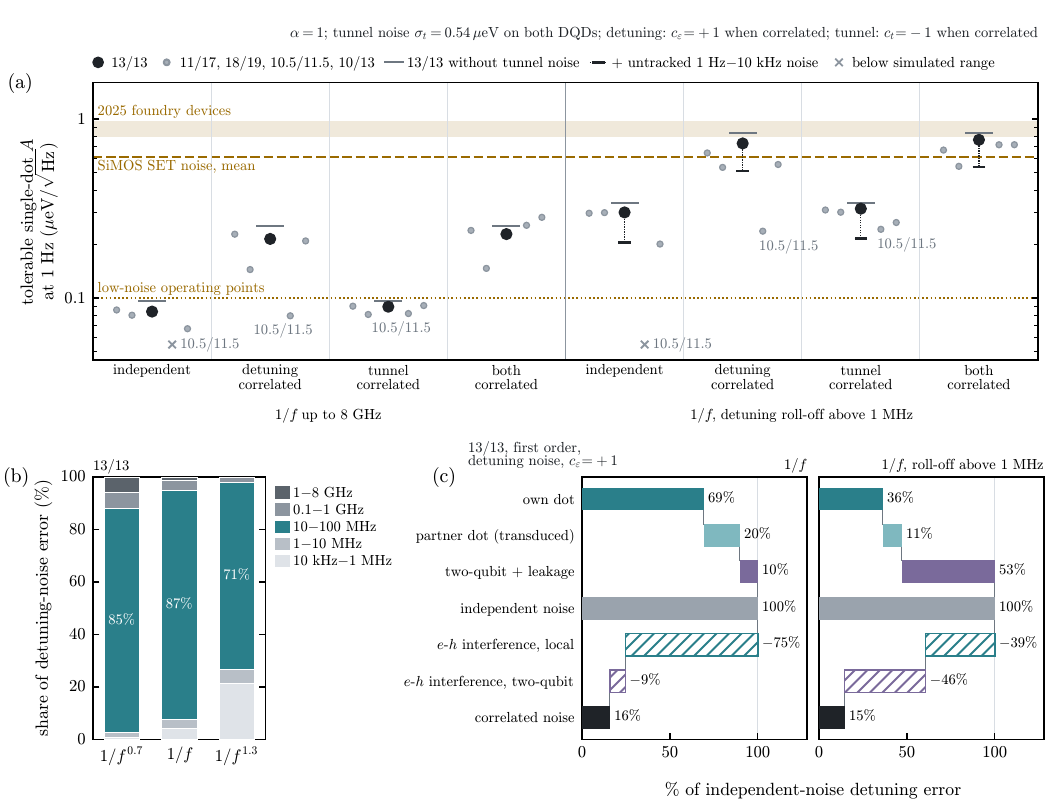}
    \caption{
Spectral and correlation dependence of the charge-noise
requirements.
(a) Tolerable single-dot noise amplitude at 1~Hz ($A$),
for a mean gate fidelity of $99\%$, with $\sigma_t=0.54~\mu$eV.
The detuning spectrum follows $1/f$ up to 8~GHz
(left) or rolls off above 1~MHz (right).
Correlated detuning and tunnel noise correspond to
$c_\varepsilon=+1$ and $c_t=-1$, respectively.
Assuming independent, equal-amplitude potential
fluctuations within each DQD,
$S_\varepsilon(f)=2A^2(1\,\mathrm{Hz}/f)$
below the roll-off.
Black markers denote $t_{c,e}/h=t_{c,h}/h=13$ GHz and gray markers
the remaining geometries. Horizontal bars exclude
tunnel noise; dotted extensions include additional
quasistatic detuning noise. Crosses indicate thresholds
below the sampled range.
Gold lines indicate reported single-dot or SET
charge-noise amplitudes at $1$ Hz \cite{Elsayed2024, Steinacker2025}
(b) Frequency-band contributions to the reference
detuning error for independent noise
($\sigma_\varepsilon=0.45~\mu$eV).
(c) First-order detuning-error decomposition for
$1/f$ noise and the 1-MHz roll-off, normalized to
independent noise. Hatched bars denote electron--hole
interference contributions for $c_\varepsilon=+1$,
leaving net errors of 16\% and 15\%, respectively.}
    \label{fig:requirements}
\end{figure*}

\subsection{Correlated noise symmetries}
Throughout this article, we have assumed that electrical noise between the electron and the hole is independent, but noise correlations can exist between spin qubits in silicon \cite{RojasArias2026, Yoneda2023}.  The interaction-mediated partner-dot susceptibility has the opposite sign of the own-dot susceptibility at the reference operating point. As a result, equal, positively correlated fluctuations partially cancel the induced local-frequency shifts of the qubits.  However, these correlations depend on the susceptibility matrix and spatial and spectral characteristics of the electrical fluctuations, rather than by charge polarity alone. The same argument applies to an electron-electron architecture, but it remains an open question as to whether an electron-hole architecture is more conducive to hosting noise sources that excite the weak direction.

What distinguishes the electron-hole architecture from an electron-electron architecture is that it may offer a distinct polarity-assisted tunnel noise cancellation mechanism. Electrostatic fluctuations can couple differently to electron and hole tunneling barriers because the carriers have opposite charges. Within the WKB description, $t_{c,q} \propto e^{-\mathcal{A}_q}$, where $\mathcal{A}_{q}$ is the barrier tunneling action. For a common fluctuation $\delta \phi(\mathbf r,t) = X(t)U(\mathbf r)$, the electron and hole's electrostatic potential energies fluctuate according to $\delta U_e = - eXU(\mathbf{r})$ and $\delta U_h = +eX U(\mathbf{r})$. We express the action response as $\delta \mathcal A_e = -e\beta_e X$ and $\delta \mathcal A_h = +e \beta_hX$ with $\beta_q$ determined by the carrier-dependent barrier profile and electrostatic lever arms. Since the dipolar coupling scales as $f_{ZZ} \propto \left (t_{c,e}t_{c,h}\right )^{-1}$, its fractional tunnel-induced fluctuation becomes
\begin{equation}
    \frac{\delta f_{ZZ}}{f_{ZZ}} \simeq -e(\beta_e - \beta_h)X
\end{equation}
It follows that 
\begin{equation}
    S_{\ln |f_{ZZ}|}(f) = e^2(\beta_e - \beta_h)^2S_X(f),
\end{equation}
where for an electron-electron architecture we would expect $\beta_e + \beta_h$. Therefore, a shared electrostatic perturbation can suppress $ZZ$ phase noise. Importantly, anti-correlation does not guarantee perfect cancellation, as $\beta_e$ need not be equal to $\beta_h$; their effective masses, confinement potentials, orbital energies and barrier profiles can differ. Due to holes having a larger effective mass than electrons in silicon, tunnel coupling decays much faster with interdot distance, demanding tighter interdot spacing to maintain the same coupling profile as the electron. In the next section, we include the addition of limiting correlation cases, $c_{\varepsilon}=+1$ and $c_t=-1$.
\subsection{Optimized operating points}
Figure \ref{fig:optima_plots} compares
the noise-dependent operating points with the $t_{c,e}/h=t_{c,h}/h = 13$ GHz reference. Across the spectral exponents considered, [Figs.  \ref{fig:optima_plots}(a-c)], optimization leads to the greatest improvement in infidelity in the tunnel-dominated regime, whereas the benefit is smaller when detuning noise dominates. Moreover, correlated detuning fluctuations substantially reduce infidelity in the latter regime, indicating that electrical covariance can be as important as the choice of tunnel couplings.

Importantly, the optimal tunnel couplings are generally asymmetric, with $t_{c,h} > t_{c,e}$ [Fig.~ \ref{fig:optima_plots}(d)]. This is qualitatively consistent with Eq.~ \eqref{eq:sus_ratios}, where the stronger coupling of the hole to charge noise manifests itself as a larger optimal tunnel coupling.

The error decomposition in Figure \ref{fig:optima_plots}(e) shows that increasing the tunnel coupling
mainly reduces the tunnel-induced errors in the tunnel-dominated regime. When detuning noise dominates, optimization alone provides a smaller improvement, whereas correlations substantially reduce the remaining detuning-induced error. The optimal operating point therefore depends on how the control sequence weights the different noise channels.

\subsection{Spectral noise requirements}
Fig. \ref{fig:requirements} illustrates why the low-frequency charge noise amplitude is insufficient to characterize gate performance. Figure \ref{fig:requirements}(a) compares the maximum-tolerated detuning noise amplitude, expressed as the amplitude spectral density at $1$ Hz, for a target gate fidelity of $99\%$, across several operating points and noise conditions. Positive detuning correlations and negative tunnel coupling correlations relax these noise requirements, while a spectral roll-off after $1$ MHz allows for substantially larger low-frequency amplitudes. For the reference $1/f$ gate with independent noise, the $99\%$ fidelity threshold increases from about $0.1$ to $0.3~\mathrm{\mu eV/\sqrt{Hz}}$ when the detuning spectrum rolls off above $1$ MHz. The corresponding detuning noise amplitude spectral densities at $30$ MHz are approximately $22$ and $14~\mathrm{peV/\sqrt{Hz}}$, respectively. For pure $1/f$ noise, positively correlated detuning fluctuations increase this threshold to about $55~\mathrm{peV/\sqrt{Hz}}$, or $59~\mathrm{peV/\sqrt{Hz}}$ when tunnel noise is also anti-correlated.

The spectral dependence comes from the frequency response of the refocusing sequence: the $10-100$ MHz band contributes about $71-87\%$ of the independent detuning noise error across the investigated spectral exponents [Fig. \ref{fig:requirements}(b) ]. Fig. \ref{fig:requirements}(c) connects the correlation-dependence to the interaction-mediated partner-dot noise susceptibility derived in Eq.~ \eqref{eq:susceptibilities}. For $1/f$ noise, partner-dot noise accounts for roughly $20\%$ of the independent first-order detuning noise. Positive detuning correlation results in destructive interference between the two detuning noise responses, reducing the net error to about $16\%$ of its independent noise value. With a spectral roll-off, the relative contribution of two-qubit and leakage errors increases, while correlated noise reduces the first-order detuning error to approximately $15\%$ of its independent value.

\section{Speed-noise tradeoff}
\begin{figure*}[t!]
    \centering
    \includegraphics[
        width=0.9\textwidth
    ]{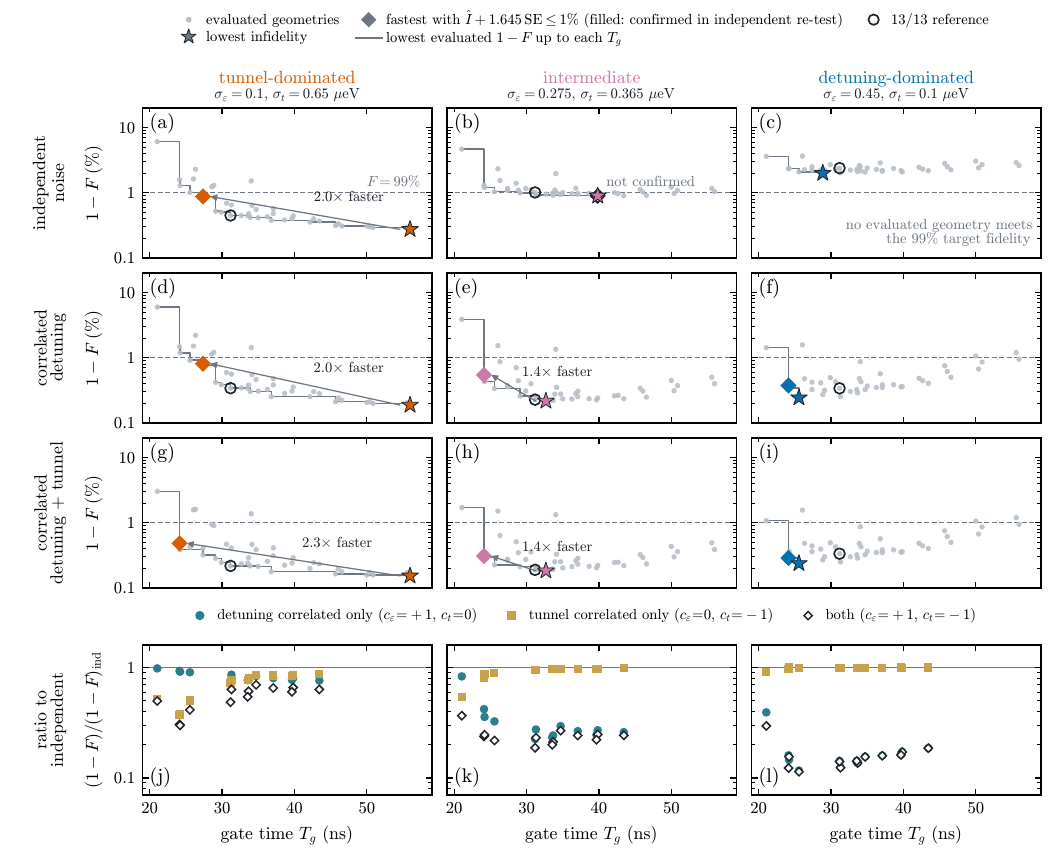}
    \caption{Speed--fidelity tradeoff for $1/f$ noise in the
three noise regimes of Fig.~\ref{fig:optima_plots}.
(a)--(c) Independent noise;
(d)--(f) correlated detuning noise
($c_\varepsilon=+1$, $c_t=0$);
(g)--(i) correlated detuning and tunnel noise
($c_\varepsilon=+1$, $c_t=-1$).
Grey markers denote the 42 evaluated geometries,
stars the minimum-infidelity configurations,
and rings the $t_{c,e}/h=t_{c,h}/h=13$ GHz reference.
Diamonds indicate the fastest evaluated configurations
satisfying $\hat I+1.645\mathrm{SE}(\hat I)\leq1\%$,
filled when confirmed on independent noise realizations.
Lines denote the sampled Pareto fronts; labels give
the speedup relative to the minimum-infidelity gate.
(j)--(l) Infidelity relative to independent noise
for the 13 geometries evaluated under all four
noise-correlation conditions.
}
\label{fig:speed_noise}
\end{figure*}

Figure \ref{fig:speed_noise} shows the tradeoff between gate time and infidelity across the three noise regimes considered in Fig.~\ref{fig:optima_plots}. In the tunnel-dominated regime, larger tunnel couplings generally reduce infidelity at the expense of gate speed. However, the fastest gates satisfying the $99\%$ fidelity criterion are about $2-2.3$ times faster than the corresponding minimum-infidelity gates [Figs.~\ref{fig:speed_noise}(a),(d), and (g)]. In the intermediate and detuning-dominated regimes, correlations allow the fidelity target to be reached where independent noise prevents or limits its attainment among the evaluated geometries.

Figures \ref{fig:speed_noise}(j)-(l) distinguish the effects of detuning and tunnel noise correlations. Tunnel anti-correlation is mostly beneficial in the tunnel-dominated regime, whereas positive detuning correlation becomes more important as detuning noise dominates. These results are consistent with the error contribution in Fig.~\ref{fig:optima_plots}(e) and the interference mechanism identified in Fig.~\ref{fig:requirements}(c).

\section{Discussion and outlook}
\label{sec:discussion}
In this work, we have shown that spin-conditioned charge displacements, generated by magnetic field gradients and site-dependent hole $g$-tensors, produce an electrostatically mediated conditional dipole-dipole interaction in adjacent electron and hole DQDs. For representative device parameters ($t_{c,e}/h = t_{c,h}/h = 13$ GHz and $R=185$ nm), our model predicts a dipolar coupling $f_{ZZ}$ of about 20 MHz. Importantly, although the symmetry point suppresses first-order detuning sensitivity to $f_{ZZ}$, it does not provide corresponding sweet spots for the individual qubit frequencies, which retain both own-dot and partner-dot charge susceptibilities. When combined with representative experimentally measured SiMOS charge-noise amplitudes, these susceptibilities yield $T^*_2$ times comparable to the entangling-gate duration. With simultaneous CPMG-2 refocusing and short-CORPSE pulses on the hole, the calibrated gate takes 31 ns and has an intrinsic control infidelity of $1-F_{\rm coh}=7.3\times10^{-5}$, including leakage. The additional error from charge noise depends on the noise spectrum sampled by the refocusing sequence.

Across the noise spectra and amplitude ratios considered, the optimized gate durations range from about 25 to 65 ns. The resulting fidelities depend on how much detuning noise falls in the frequency band sampled by the pulses, so devices with the same low-frequency RMS noise can have different gate errors.

Correlated detuning fluctuations can reduce qubit-frequency noise when they predominantly shift the two detunings along a direction to which the qubit frequencies are weakly sensitive. This mechanism can also operate in electron–electron devices. Opposite carrier polarities offer a second possibility: if a common electrostatic perturbation increases one tunnel coupling and decreases the other, their contributions to fluctuations in the accumulated $ZZ$ phase can partially cancel. Determining whether either effect is appreciable in a given device requires measuring the charge-noise correlations between the two DQDs and the response of each tunnel coupling to a common electrostatic perturbation.

A first experimental test would be to measure the EDSR frequency of one qubit in an ambipolar device for each spin state of its partner. The predicted separation between the two resonance frequencies is $|f_{ZZ}|$. Measuring how this separation varies with the tunnel coupling in each DQD would help distinguish the proposed dipolar interaction from other sources of state-dependent frequency shifts. Measurements of the charge-noise spectra, charge susceptibilities, hole $g$ tensors, and magnetic field gradients in the same device would then allow us to estimate the gate duration and fidelity under experimentally characterized conditions.

In future work, we plan to explore whether the transverse coupling can be used for entangling gates when the electron and hole spins are tuned near resonance. In larger DQD arrays, the $R^{-3}$ dependence of the bare dipolar interaction could guide the choice of qubit spacings, while distinct resonance frequencies could allow selective qubit addressing. Extending the model to include valley states and higher orbital levels would help establish whether leakage into these states places additional limits on gate fidelity.

 An immediate experimental question is whether ambipolar SiMOS devices can support the longitudinal field gradients assumed in our gate-speed estimates. Measurements of electron–hole noise correlations, separately for detuning and tunnel-coupling fluctuations, would also test whether the predicted noise suppression can be realized. For the reference gate with independent detuning noise, the low-frequency noise amplitude alone is insufficient to predict fidelity: the gate also samples fluctuations in the tens-of-megahertz range, near the inverse gate duration. Measuring the noise spectrum in this band would allow the gate fidelity to be estimated from device-specific data.

\begin{acknowledgments}
This research was undertaken thanks in part to funding from the Canada First Research Excellence Fund (Transformative Quantum Technologies) and Canada’s Natural Sciences and Engineering Research Council (NSERC).
\end{acknowledgments}

\newpage
\bibliography{apssamp}
\newpage
\clearpage
\onecolumngrid


\clearpage
\onecolumngrid

\pagenumbering{roman}

\begin{center}

{\large Supplemental Material for\par}

\vspace{0.3em}

{\large\bfseries
Dipolar Ising Coupling Between Electron and
Hole Spin Qubits in Ambipolar SiMOS Quantum Dots
\par}

\vspace{1em}

{\normalsize
Declan Walden$^{1, 2}$,
Bohdan Khromets$^{1,2}$,
Jonathan Baugh$^{1,3}$
\par}

\vspace{0.7em}

{\small\itshape
$^{1}$Institute for Quantum Computing,
University of Waterloo, Waterloo, Ontario N2L 3G1, Canada
\par}

{\small\itshape
$^{2}$Department of Physics and Astronomy, University of Waterloo, Waterloo, Ontario N2L 3G1, Canada
\par}

{\small\itshape
$^{3}$Department of Chemistry, University of Waterloo, Waterloo, Ontario N2L 3G1, Canada
\par}

\vspace{0.5em}

\end{center}

\vspace{2em}

\setcounter{equation}{0}
\setcounter{figure}{0}
\setcounter{table}{0}
\setcounter{section}{0}

\renewcommand{\theequation}{S\arabic{equation}}
\renewcommand{\thefigure}{S\arabic{figure}}
\renewcommand{\thetable}{S\arabic{table}}
\renewcommand{\thesection}{S\arabic{section}}

\section{Optimal tunnel coupling analysis}
\label{sec:tc_analysis}
\subsection{Reduced model optima}
This section discusses the origin of the tunnel coupling optimum within the reduced model; physical operating points are obtained via control optimization and subsequent spin-charge simulations.
Recall from the main text that we introduced the following reparameterization 
\begin{equation}
    t_{c,e} = \sqrt{r P\tau_{ZZ}}, \ t_{c,h} = \sqrt{P\tau_{ZZ}/r},
    \label{eq:reparam}
\end{equation}
where $r = t_{c,e} / t_{c,h}$, $P=2A \delta \varepsilon^{||}_e \delta \varepsilon^{||}_h$, and $A = \eta_{\text{scr}}e^2d_ed_h/8\pi\epsilon_{\text{eff}} h R^3$. This allows one to define
\begin{equation}
        \text{Var}(\delta \phi_{\text{qs}}) = \frac{\pi^2 \beta}{P \tau_{ZZ}}F_t + \frac{\pi^2 \beta^2}{P^2 \tau^2_{ZZ}}F_{\varepsilon}
\end{equation}
and therefore
\begin{equation}
    \mathcal{C} = \frac{c_1 \beta}{\tau_{ZZ}} + \frac{c_2 \beta^2}{\tau_{ZZ}^2} + Q(\zeta)\tau^{\alpha},
\end{equation}
with
\begin{equation}
\begin{aligned}
    F_t(r) &= \frac{B_{t,e}}{r} + rB_{t,h}\\
    F_{\varepsilon}(r) &= \frac{9}{32} \left [ \frac{B^2_{\varepsilon, e}}{r^2} + r^2B^2_{\varepsilon, h}\right ]
\end{aligned}
\end{equation}
such that 
\begin{equation}
\begin{aligned}
    c_1 &= \pi^2 F_t/20P, ~ c_2 = \pi^2 F_{\varepsilon}/20P^2, ~ Q(\zeta) = 64B_{q,\varepsilon}\left ( \pi/4\right )^{\zeta+2}C_2(1+\zeta)(\delta \varepsilon^2_e/r + r\delta \varepsilon^2_h)/5h^2P\\
    N_{q,\varepsilon} &=  \sigma^2_{\text{ref}} \zeta f^{\zeta}_l/\left(1-e^{-\zeta L_r}\right ), \ \zeta = \alpha - 1, ~ L_r = \ln(f_{u}/f_l), ~
     \beta = \begin{cases}
    \frac{\tau^{\alpha-1}_{ZZ} - T^{\alpha-1}_{\text{exp}}}{1 - \alpha} & \text{if } \alpha \neq 1\\
    \ln \left (\frac{T_{\text{exp}}}{\tau_{ZZ}} \right ) & \text{if } \alpha = 1,
    \end{cases}
\end{aligned}
\end{equation}

We solve the condition $\partial \mathcal{C}/\partial \tau_{ZZ} = 0$ for each $\alpha$, which determines $\beta$
\begin{equation}
\begin{aligned}
   c_1 \left (\beta'\tau_{ZZ}^2 - \beta \tau_{ZZ} \right ) + c_2\left (2\beta \beta' \tau_{ZZ} - 2\beta^2 \right ) + \alpha Q(\zeta)\tau_{ZZ}^{\alpha+2} = 0,
   \label{eq:stat_condition}
\end{aligned}
\end{equation} 
The above equation does not have a straightforward analytical solution, so
we consider the simplification of Eq.~\eqref{eq:stat_condition} for two limits: detuning dominated and tunnel coupling dominated noise. The former occurs when $c_1\beta/\tau \ll c_2\beta^2/\tau^2$ and the latter occurs when $c_2\beta^2/\tau^2 \ll c_1\beta/\tau$.
This allows one to establish asymptotic stationary conditions on the gate time and infidelity
\begin{equation}
    c_1(\beta - \tau_{ZZ} \beta') = \alpha Q(\zeta)\tau^{\alpha+1}_{ZZ}
    \label{eq:tc_dom_condition}
\end{equation}
for tunnel coupling noise and 
\begin{equation}
    2c_2\beta\left (\beta - \tau_{ZZ} \beta' \right ) = \alpha Q(\zeta)\tau^{\alpha+2}_{ZZ}
    \label{eq:de_dom_condition}
\end{equation}
for detuning dominated noise.\\
We define $L = \ln(T_{\text{exp}}/\tau_{ZZ})$ so that $\beta = \frac{T^{\zeta}_{\text{exp}}}{\zeta}\left (1 - e^{-\zeta L} \right )$. Note that at $\zeta \rightarrow 0$, $\beta \rightarrow L$ since $1-e^{-\zeta L} = \zeta L + O(\zeta^2)$. To study perturbations away from $\alpha=1$, we define $L^{*} = L_0 + \delta_n$ such that $\zeta \ll 1$, where $\delta_n$ is a perturbation away from $\alpha=1$ and $L_0$ corresponds to the case when $\alpha=1$. This allows one to express $\tau_{ZZ} = T_{\text{exp}}e^{-L}$. We also define the quasistatic contribution to the average gate infidelity as $I_{\text{qs}} = c_n\beta^{k}/\tau^k_{ZZ}$ and the CPMG contribution as $I_{\text{CPMG}} = Q\tau^{\alpha}_{ZZ}$ such that $I_{\text{tot}} = I_{\text{qs}} + I_{\text{echo}}$, where $k=1$ corresponds to tunnel-dominated noise and $k=2$ corresponds to detuning-dominated noise.

\subsubsection{Marginal $1/f$ noise $\alpha=1$}
Here $\beta = \ln (T_{\rm exp}/\tau_{ZZ})$, where $T_{\text{exp}} \gg \tau_{ZZ}$, coupling $\tau_{ZZ}^*$ logarithmically to $T_{\rm exp}$. In the tunnel-dominated limit, the optimal tunnel coupling corresponds to
\begin{equation}
\begin{aligned}
    \tau^{t_c}_{ZZ}(0) &\propto \sqrt{\frac{c_1}{Q}} \left [ W_0(\Gamma)\right ]^{1/2},
    \quad
    \Gamma=\frac{2Q}{c_1}(T_{\text{exp}}e)^2,\\
    t^{t_c}_{c}(0) &\propto \sqrt{P}\left (\frac{c_1}{Q} \right )^{1/4}\left [ W_0\left (\Gamma \right ) \right ]^{1/4},\\
    \mathcal{I}^{t_c}_{ZZ}(0) &\propto \sqrt{c_1Q}
    \left[
    W_0(\Gamma)
    \right]^{1/2}
    \label{eq:scaling-alpha-1-tc}
\end{aligned}
\end{equation}
where $W_0$ denotes the principal branch of the Lambert $W$ function. When detuning noise dominates, 
\begin{equation}
    L(L+1)e^{3L} = \gamma,
    \quad
    \gamma = \frac{QT^3_{\text{exp}}}{2c_2}
    \label{eq:scaling-alpha-1-detuning}
\end{equation}
However, $\gamma \gg 1$ for realistic parameters by construction. This necessarily implies that $L \gg 1$ and therefore $L(L+1) \simeq L^2$. Thus, Eq.~\eqref{eq:scaling-alpha-1-detuning} reduces to $Le^{3L/2} = \sqrt{\gamma}$ and we get the following
\begin{equation}
\begin{aligned}
    \tau^{\varepsilon}_{ZZ}(0) &\propto \left (\frac{c_2}{Q} \right )^{1/3}\left [ W_0\left (\frac{3}{2}\sqrt{\gamma} \right )\right ]^{2/3},\\
    t^{\varepsilon}_{c,q}(0) &\propto \sqrt{P} \left (\frac{c_2}{Q} \right )^{1/6}\left [W_0\left ( \frac{3}{2}\sqrt{\gamma}\right ) \right ]^{1/3},\\
   \mathcal{I}^{\varepsilon}_{ZZ}(0) &\propto \left ( c_2Q^2\right )^{1/3}\left [W_0\left (\frac{3}{2}\sqrt{\gamma} \right ) \right ]^{2/3}
    \label{eq:scaling-alpha-1-de}
\end{aligned}
\end{equation}
The detuning-dominated limit has a stronger dependence on $Q/c_k$ than the tunnel-dominated limit. However, the latter condition flips if the quasistatic contribution of the tunnel coupling noise becomes enough to exceed that of the detuning noise. For the parameter range considered here, the numerical solutions satisfy $ \tau^{*, t_c}_{ZZ} < \tau^{*, \varepsilon}_{ZZ} < \tau^{*}_{ZZ}$.

For $\alpha=1$, we can compare the quasistatic noise contribution to the echo noise contribution. When $\zeta \rightarrow 0$ and $L \gg 1$, we get the following contributions:
\begin{equation}
\begin{aligned}
    \frac{\mathcal{I}_{\text{qs}}}{\mathcal{I}_{\text{tot}}} &= \frac{1}{k+1}\\
    \frac{\mathcal{I}_{\text{echo}}}{\mathcal{I}_{\text{tot}}} &= \frac{k}{k+1},
\end{aligned}
\end{equation}
Thus, in the tunnel-dominated regime, approximately half the cost is quasistatic, whereas in the detuning-dominated regime, approximately $1/3$ is quasistatic and $2/3$ is echo. This occurs because $\mathcal{I}_{\text{qs}} \propto \tau^{-2}_{ZZ}$ in the detuning-dominated regime, so the gate can afford to run longer to reduce quasistatic dephasing, and therefore introduce more echo noise.

We can also consider the quasistatic contribution against the echo contribution to the total cost like we did for $\alpha=1$. Assuming that $\zeta > 0$ such that $L \gg 1/\zeta$, it follows that
\begin{equation}
\begin{aligned}
    \frac{\mathcal{I}_{\text{qs}}}{\mathcal{I}_{\text{tot}}} &= \frac{\alpha}{\alpha+k}\\
    \frac{\mathcal{I}_{\text{echo}}}{\mathcal{I}_{\text{tot}}} &= \frac{k}{\alpha+k}
\end{aligned}
\end{equation}
These relations establish that the quasistatic contribution is enhanced for $\alpha > 1$ relative to the echo contribution in the tunnel-dominated regime, reflecting the fact that low-frequency noise dominates in this regime. However, in the detuning-dominated regime, the echo contribution is enhanced and exceeds that of the quasistatic contribution until $\alpha=2$, which is again due to the quadratic sensitivity of the quasistatic noise to detuning.

Similarly, for $\zeta < 0$,
\begin{equation}
\begin{aligned}
    \frac{\mathcal{I}_{\text{qs}}}{\mathcal{I}_{\text{tot}}} &= \frac{\alpha}{\alpha + k(2-\alpha)}\\
    \frac{\mathcal{I}_{\text{echo}}}{\mathcal{I}_{\text{tot}}} &= \frac{k(2-\alpha)}{\alpha + k(2-\alpha)}
\end{aligned}
\end{equation}
Here, the echo contribution dominates since high-frequency noise dominates in this regime, and as we saw previously, the echo contribution is enhanced for the detuning-dominated regime.

\subsection{Spectral pivot geometry and filter-weighted probe frequency}
For a power law PSD normalized over a fixed reference band, the derivative of an error channel with respect to $\alpha$ can be expressed as the logarithmic distance between a local PSD pivot and the filter's logarithmic centroid.

Consider a noise spectrum normalized such that
\begin{equation}
    S(f) = N(\zeta)f^{-(1 + \zeta)},
\end{equation}
which we introduced in the main text, where $\alpha = 1 + \zeta$. For the normalization used throughout this work,
\begin{equation}
    N(\zeta)=
    \frac{\sigma_{\rm ref}^2\zeta f_l^\zeta}
    {1-e^{-\zeta L_r}},
\end{equation}
where $L_r=\ln(f_{u}/f_l)$. For a local pivot around $\zeta =0$ $(\alpha = 1)$,
\begin{equation}
\frac{\partial \ln N}{\partial \zeta} \bigg |_{\zeta = 0} = \ln \sqrt{f_l f_{u}}
\end{equation}
We call $f_p = \sqrt{f_lf_u}$ the pivot frequency in log-space, which equals $100$ kHz for our bandwidth.
Therefore, the pivot frequency is fixed by the noise calibration process and is the frequency about which the normalized noise spectrum remains stationary under changes in the spectral exponent.

Now consider an error term generated by an arbitrary noise channel
\begin{equation}
    \chi^{\text{deph}} = \int S(f)F(f)df,
\end{equation}
where $F(f)$ is some filter function. Differentiating with respect to $\zeta$ at $\alpha=1$ yields
\begin{equation}
\begin{aligned}
    \frac{d \ln \chi^{\text{deph}}}{d \zeta} \bigg|_{\zeta = 0} &= \ln f_p - \frac{\int \left (\ln f\right )f^{-1}F(f)df}{\int f^{-1}F(f)df}\\
    &= \ln \left (\frac{f_p}{f_{\text{probe}}} \right ),
\end{aligned}
\end{equation}
where
\begin{equation}
\ln f_{\rm probe}
=
\frac{\int(\ln f)f^{-1}F(f)df}
{\int f^{-1}F(f)df}.
\end{equation}
The quantity $f_{\text{probe}} = \exp \left (\langle \ln f \rangle_F \right )$ is the logarithmic centroid of the frequencies contributing to the error channel. Changing the spectral exponent probes the logarithmic distance between the PSD pivot point and the effective frequency sampled by the filter $F$.

For the CPMG-2 filter,
\begin{equation}
    F(f) = 16 \frac{\sin^6(\pi f \tau/4)\cos^2(\pi f \tau/4)}{(\pi f \tau/2)^2}
\end{equation}
the logarithmic centroid evaluates to
\begin{equation}
    f_{\text{CPMG}} = \frac{c_{\text{CPMG}}}{\tau}, \ 
    c_{\text{CPMG}} = \frac{4}{\pi}\exp\left ( -C_2'(1)/C_2(1)\right ) \approx 1.07
\end{equation}
Thus, $-\ln c_{\text{CPMG}}$ is the logarithmic shift of the echo sampling frequency from the inverse gate-time scale set by the shape of the CPMG-2 filter.
Crucially, since $f_{\text{CPMG}} > f_p$, increasing $\alpha$ lowers the sampled noise for CPMG-2 noise.
We carry out the same analysis for quasistatic noise and find that since $f_{\text{qs}} \approx 642 \text{ kHz} > f_p$, increasing $\alpha$ lowers the sampled noise for quasistatic noise, but $f_{\text{qs}} < f_{\text{CPMG}}$.
Furthermore, this logarithmic centroid distance says that quasistatic noise samples $f_q = 1/\sqrt{T_{\text{exp}}\tau_{ZZ}}$, which is the geometric mean of the upper and lower cutoffs. Finally, this means that because the $1/f$ spectrum contains equal noise power per logarithmic frequency interval, the sampled frequency is the logarithmic midpoint between the infrared cutoff and the inverse gate time.

\section{Electric dipole spin resonance}
\label{sec:edsr_derivation}
Here, we derive the effective EDSR Hamiltonian to second order in the orbital off-diagonal couplings.
We consider independent electron ($q=e$) and hole ($q=h$) sectors, each
described by orbital Pauli matrices $\tau^{(q)}$ and spin Pauli matrices
$\sigma^{(q)}$. As we saw in the main text, the local orbital Hamiltonian is
\begin{equation}
\begin{aligned}
H_{\text{loc}}=&\sum_{q=e,h}\Bigg[
\frac{\varepsilon_q(t)}{2}\tau_z^{(q)}
+t_{c,q}\tau_x^{(q)}
+\frac{E_{Z,q}}{2}\sigma_z^{(q)}
+\frac{\delta\varepsilon_q^{\parallel}}{2}\tau_z^{(q)}\sigma_z^{(q)}\\
&+ \frac{\delta\varepsilon_q^{\perp}}{2}\tau_z^{(q)}\sigma_x^{(q)}\Bigg], \ \varepsilon_q(t)=\varepsilon_{0,q}+\varepsilon_{ac}^{(q)}\cos(\omega_q t)
\end{aligned}
\label{eq:full_hamiltonian_edsr}
\end{equation}
We now rotate the orbital basis by the \emph{static} sweet-spot angle
$\theta_{0,q}$ defined by
\begin{equation}
\cos\theta_{0,q}=\frac{\varepsilon_{0,q}}{\Delta_{0,q}},
\qquad
\sin\theta_{0,q}=\frac{2t_{c,q}}{\Delta_{0,q}},
\qquad
\Delta_{0,q}=\sqrt{\varepsilon_{0,q}^2+4t_{c,q}^2},
\end{equation}
with
\begin{equation}
\tilde\tau_z=\cos\theta_{0,q}\,\tau_z+\sin\theta_{0,q}\,\tau_x,
\qquad
\tilde\tau_x=-\sin\theta_{0,q}\,\tau_z+\cos\theta_{0,q}\,\tau_x.
\end{equation}
At the sweet spot, $\varepsilon_{0,q}=0$, so $\Delta_{0,q}=2t_{c,q}$,
$\cos\theta_{0,q}=0$, and $\sin\theta_{0,q}=1$. In this basis, the Hamiltonian can be written as $H_{\text{loc}}=H_{0,q}+V_q$, where
\begin{equation}
H_{0,q}=\frac{\Delta_{0,q}}{2}\tilde\tau_z^{(q)}+\frac{E_{Z,q}}{2}\sigma_z^{(q)}
\end{equation}
and the orbital off-diagonal perturbations are
\begin{equation}
\begin{aligned}
V_e=&-v_e(t)\tilde\tau_x^{(e)}
-b_e\,\tilde\tau_x^{(e)}\sigma_z^{(e)}
-g_e\,\tilde\tau_x^{(e)}\sigma_x^{(e)},\\
V_h=&-v_h(t)\tilde\tau_x^{(h)}
-b_h\,\tilde\tau_x^{(h)}\sigma_z^{(h)}
-g_h\,\tilde\tau_x^{(h)}\sigma_x^{(h)},
\label{eq:perturbations}
\end{aligned}
\end{equation}
with
\begin{equation}
v_q(t)=\frac{\varepsilon_{ac}^{(q)}}{2}\cos(\omega_q t),
\qquad
b_q=\frac{\delta\varepsilon_q^{\parallel}}{2},
\qquad
g_q=\frac{\delta\varepsilon_q^{\perp}}{2}.
\end{equation}

To eliminate the orbital off-diagonal terms to leading order, we perform a
Schrieffer-Wolff transformation \cite{Bravyi2011}
\begin{equation}
H_{\rm eff}^{(q)}=e^{S_q}H_{\text{loc}} e^{-S_q} + i\hbar  \left (\partial_t e^{S_q} \right )e^{-S_q},
\label{eq:SW_transformation_eqn}
\end{equation}
with $S_q$ chosen so that to first order,
\begin{equation}
V_q+[S_q,H_{0,q}]+i\hbar\dot S_q=0.
\end{equation}

To justify the expansion of the Schrieffer-Wolff transformation up to first-order, $H^{(q)}_{\mathrm{eff}} = H_0 + \frac{1}{2}[S,V] + O(||S||^3)$ after first-order cancellation, we must have that $||S||\ll 1$. This is equivalent to the following conditions:
\begin{equation}
\begin{aligned}
\left\lvert \frac{\varepsilon^{(q)}_{ac}/2}{\Delta_{0,q} - E_{Z,q}} \right\rvert, \
\left\lvert \frac{\delta \varepsilon^{\parallel}_q}{2\Delta_{0,q}} \right\rvert, \ \left\lvert
\frac{\delta \varepsilon^{\perp}_q}
     {2(\Delta_{0,q}-E_{Z,q})}
\right\rvert
    \ll 1 \\
\end{aligned}
\label{eq:convergent_criterion}
\end{equation}
Applying Eq.~\eqref{eq:SW_transformation_eqn} and projecting onto the orbital ground state gives the following Rabi frequencies
\begin{equation}
    f_{R,q} = \frac{\delta \varepsilon^{\perp}_q \varepsilon^{(q)}_{\mathrm{ac}}t_{c,q}}{h(4t^2_{c,q} - E^2_{Z,q})}
\end{equation}
In the limit when $E_{Z,q} \ll 2t_{c,q}$,
\begin{equation}
    f_{R,q} = \frac{\delta \varepsilon^{\perp}_q \varepsilon^{(q)}_{\mathrm{ac}}}{4ht_{c,q}}
\end{equation}
Thus, both the electron and hole acquire a longitudinal Zeeman modulation and a transverse
EDSR drive.

We now consider how the dipolar interaction shifts during EDSR of the electron and the hole. In the orbital basis,
\begin{equation}
\begin{aligned}
     \mathcal J_{zz}^{(0)}
    &=
    \frac{\eta_{\text{scr}}}{4\pi\epsilon_{\text{eff}} R^3}
    \left[
    \boldsymbol{\delta p}_e\cdot\boldsymbol{\delta p}_h
    -
    3
    \left(\boldsymbol{\delta p}_e\cdot\hat{\mathbf R}\right)
    \left(\boldsymbol{\delta p}_h\cdot\hat{\mathbf R}\right)
    \right]\\
    &= \eta_{\text{scr}}\frac{e^2d_ed_h}{8\pi \epsilon_{\text{eff}} R^3}\tau^{(e)}_z\tau^{(h)}_z\\
    &= K\tau^{(e)}_z\tau^{(h)}_z
\end{aligned}
\end{equation}
We perform a single-dot Schrieffer-Wolff transformation, using the approximation that $K \ll \Delta = 2t_{c,q}$ and $E_{Z,q} \ll \Delta_{0,q}$. Transforming to the orbital eigenbasis and applying the unitary transformations given by $S_q$ gives
\begin{equation}
    H^{(0)}_{\mathrm{eff}, ZZ} = K \left (e^{S_e}\tilde{\tau}^{(e)}_{x}e^{-S_e} \right )\left (e^{S_h}\tilde{\tau}^{(h)}_{x}e^{-S_h} \right )
\end{equation}
Keeping the leading nonvanishing contribution, which is first order in the SW transformation of each orbital sector, we obtain
\begin{equation}
\begin{aligned}
    H^{(0)}_{\mathrm{eff}, ZZ} &\approx K\left (\langle g_e |\left [S_e, \tilde{\tau}^{(e)}_x \right ]| g_e \rangle \right )\left (\langle g_h | \left [S_h, \tilde{\tau}^{(h)}_x \right ] | g_h \rangle \right )
\end{aligned}
\end{equation}
Here,
\begin{equation}
\begin{aligned}
    \langle g_e |\left [S_e, \tilde{\tau}^{(e)}_x \right ]| g_e \rangle &=\frac{2b_e}{\Delta_{0,e}}\sigma^{(e)}_z + \frac{2g_e \Delta_{0,e}}{M_e}\sigma^{(e)}_x + \frac{2v_e(t)}{\Delta_{0,e}}\\
        \langle g_h |\left [S_h, \tilde{\tau}^{(h)}_x \right ]| g_h \rangle &=  \frac{2b_h}{\Delta_{0,h}}\sigma^{(h)}_z + \frac{2g_h\Delta_{0,h}}{M_h}\sigma^{(h)}_x + \frac{2v_h(t)}{\Delta_{0,h}},
\label{eq:S_comm_dip}
\end{aligned}
\end{equation}
where $\ket{g_q}$ is the orbital ground state of the hole and the electron, and $M_q \equiv \Delta^2_{0,q} - E^2_{Z,q}$. Using the resonance frequencies $f_{d,q} \simeq f_q$ define the unitary operator
\begin{equation}
    U(t) = \exp \left [i\pi t\left ( f_{d,e}\sigma^{(e)}_z + f_{d,h}\sigma^{(h)}_z\right ) \right ]
\end{equation}
The full Hamiltonian is $H_{\mathrm{tot}} = H^{(h)}_{\mathrm{eff}} + H^{(e)}_{\mathrm{eff}} + H^{(0)}_{\mathrm{eff},ZZ}$. In the rotating frame,
\begin{equation}
\begin{aligned}
    \frac{\tilde{H}_{\mathrm{tot}}}{h} &= \frac{f_e - f_{d,e}}{2}\sigma^{(e)}_z + \frac{f_h - f_{d,h}}{2}\sigma^{(h)}_z - \frac{f_{R,e}}{2}\sigma^{(e)}_x - \frac{f_{R,h}}{2}\sigma^{(h)}_x+\frac{f_{ZZ}}{4}\sigma^{(e)}_z\sigma^{(h)}_z,
\end{aligned}
\end{equation}
which occurs when $f_e \neq f_h$, where $f^{(0)}_{ZZ} = 4 \mathcal{J}{_{ZZ}}/h$, as defined in the main text.
Notice that the latter is fully consistent with what we presented in the main text.
A transverse term becomes resonant when the qubits are brought near mutual resonance:
\begin{equation}
\begin{aligned}
    \frac{\tilde{H}_{\mathrm{tot}}}{h} &= \frac{f_e - f_{d,e}}{2}\sigma^{(e)}_z + \frac{f_h - f_{d,h}}{2}\sigma^{(h)}_z - \frac{f_{R,e}}{2}\sigma^{(e)}_x - \frac{f_{R,h}}{2}\sigma^{(h)}_x+\frac{f^{(0)}_{zz}}{4}\sigma^{(e)}_z\sigma^{(h)}_z  -2f_{XY}\left (\sigma^{(e)}_{x}\sigma^{(h)}_{x} + \sigma^{(e)}_{y}\sigma^{(h)}_{y}\right ),
\end{aligned}
\end{equation}
where
\begin{equation}
\begin{aligned}
    f_{XY} &= K\frac{g_eg_h\Delta_{0,e}\Delta_{0,h}}{hM_e M_h} \simeq K \frac{\delta \varepsilon^{(e)}_{\perp}\delta \varepsilon^{(h)}_{\perp}}{16 ht_{c,e}t_{c,h}}.
\end{aligned}
\end{equation}
For the electron-hole detuning considered here it is rapidly rotating and neglected. Moreover, the electron-hole frequency separation is on the order of several GHz, so we do not expect to observe the manifestation of this term in an actual experiment.

Fix the hole in a $\sigma^{(h)}_z = s$ eigenstate, $s=\pm 1$. Then the two electron EDSR resonances are therefore
\begin{equation}
    f^{(e)}_{\pm} = f_e \pm \frac{f_{ZZ}}{2}
\end{equation}
Hence, $\Delta f_{\text{EDSR}} = |f_{ZZ}|$. Suppose $\bar B_{\parallel} = 0.2$ T, $\delta \varepsilon^{(e)}_{\perp} \approx 3.03$ $\mu$eV for $\frac{\partial B_{\perp}}{\partial z} = 0.70$ mT/nm, and $\varepsilon^{(e)}_{ac} = 1-35$ $\mu$eV for $t_{c,q}/h \in [5,25]$ GHz. Moreover, we adopt the dot-resolved symmetric $g$-tensors from the optimal Hamiltonian fit of Liles et al \cite{Liles2024} on hole-spin qubits in MOS silicon. Importantly, the interdot axis in Liles 2024 is defined as the $y$-axis, so we apply a coordinate-basis transformation such that $(x_c, y_c, z_c) = (z_s, x_s, y_s)$, matching our coordinate system.
\begin{equation}
\begin{aligned}
    \overset{\leftrightarrow}{\mathbf{g}}_{h,L} &= \begin{pmatrix}
        -0.78 & -1.13 & -1.45\\
        -1.13 & 0.85 & -0.27\\
        -1.45 & -0.27 & 1.91
    \end{pmatrix} \rightarrow \overset{\leftrightarrow}{\mathbf{g}}'_{h,L} = \begin{pmatrix}
        1.91 & -1.45 & -0.27\\
        -1.45 & -0.78 & -1.13\\
        -0.27 & -1.13 & 0.85
    \end{pmatrix}\\
    \overset{\leftrightarrow}{\mathbf{g}}_{h,R} &= \begin{pmatrix}
        -0.96 & -0.94 & -1.47\\
        -0.94 & 0.78 & -0.74\\
        -1.47 & -0.74 & 1.82
    \end{pmatrix} \rightarrow \overset{\leftrightarrow}{\mathbf{g}}'_{h,R} = \begin{pmatrix}
        1.82 & -1.47 & -0.74\\
        -1.47 & -0.96 & -0.94\\
        -0.74 & -0.94 & 0.78
    \end{pmatrix}
\end{aligned}
\end{equation}
We note that this is a representative experimentally informed parameter set, not a universal SiMOS hole $g$-tensor.

For the hole, we find that 
\begin{equation}
\begin{aligned}
    E_{Z,h} &= 2|\mathbf{h_0}| \approx 16.1 \text{ }\mu \text{eV}, \
    \delta \varepsilon^{\parallel}_h &= 2\delta^{\parallel}_h \approx 4.23 \text{ }\mu \text{eV}, \ 
    \delta \varepsilon^{\perp}_h &= 2\delta^{\perp}_h = 5.62 \text{ }\mu \text{eV}
\end{aligned}
\end{equation}
This corresponds to a Rabi frequency of $f_{R,h} \approx 159$ MHz for the parameters we consider, whereas the electron has a Rabi frequency of about $f_{R,e} \approx 80$ MHz at $\varepsilon_{\text{ac}} = 21.46 \mu$eV and $19.33 \mu$eV.
\section{Noise Model, Fidelity Metrics, and Hierarchy of Approximations}
\label{sec:noise_model_details}
We distinguish the infidelity of the reduced spin model, $\mathcal I_{\mathrm{red}}$, from that of the calibrated gate in the full spin-charge Hamiltonian. The latter includes both the noiseless control error, $1-F_{\mathrm{coh}}$, and the additional error induced by charge noise, $\mathcal{I_{\mathrm{noise}}}$. The reduced model and perturbative filter functions are applied to interpret the noise mechanisms, while the performance of the calibrated gates is evaluated by stochastic propagation.
\subsection{Noise model and conventions}
Charge noise enters the $16$-state Hamiltonian of Section IV through the detuning and tunnel coupling of the two DQDs:
\begin{equation}
    H(t) = H_0(t) + \sum_c \kappa_c \xi_c(t)O_c, \ c \in \{\varepsilon_q, t_{c,q} \},
\end{equation}
with $O_{\varepsilon_q} = \tau^{(q)}_z, \kappa_{\varepsilon} = 1/2$, and $O_{t,q} = \tau^{(q)}_x$, $\kappa_t = 1$, so that $\xi_c(t)$ is the fluctuation of $\varepsilon_q$ or $t_{c,q}$ in energy units. The first term contains the always-on interaction $K\tau^{(e)}_z\tau^{(h)}_z$ and the EDSR control terms. We model the control fluctuations as zero-mean, stationary Gaussian processes with equal marginal spectra for the two detuning channels and for the two tunnel coupling channels. We first consider independent noise and subsequently introduce correlations between the electron and hole DQDs in Sec.~\ref{sec:corr_noise}. We use one-sided power spectral densities (PSDs) \cite{Clerk2010},
\begin{equation}
    \langle \xi_c(t+\tau)\xi_{c'}(t)\rangle = \delta_{cc'} \int^{\infty}_{0} S_c(f)\cos(2\pi f \tau)df, \ \sigma^2_c = \int^{f_u}_{f_l} S_c(f)df
    \label{eq:one_sided_PSD}
\end{equation}
\textbf{Spectral shapes.} Both channels share the same spectral exponent $\alpha$,
\begin{equation}
    S_t(f)=B_tf^{-\alpha}, \ S_{\varepsilon}(f) = B_{\varepsilon}g(f), \ g(f) = \begin{cases}
        f^{-\alpha}, & f \leq f_{\text{roll}},\\
        f_{\text{roll}}f^{-(\alpha + 1)}, & f > f_{\text{roll}}.
    \end{cases}
\end{equation}
The two "roll-off" models ($\alpha=1, f_{\text{roll}} = 1$ MHz and $0.2$ MHz) steepen the detuning noise spectrum by one power above $f_{\text{roll}}$. These spectra are normalized to the same integrated RMS over the reference band. The latter scale is motivated by the cutoff fit reported in \cite{Gungordu2019} for a Si/SiGe spin qubit, though this is device-dependent. The tunnel spectrum is a pure power law.

\noindent\textbf{Normalization} The amplitudes $B_t$ and $B_{\varepsilon}$ are fixed by the RMS over the low-frequency (LF) reference band $[f^{\text{ref}}_{\text{min}}, f^{\text{ref}}_{\text{max}}] = [10 \text{ kHz}, 1 \text{ MHz}]$,
\begin{equation}
    \int^{f_u}_{f_l} S_t df = \sigma^2_{t, \text{LF}}, \ \int^{f_u}_{f_l} S_{\varepsilon}df = \sigma^2_{\varepsilon, \text{LF}}.
\end{equation}
This band is merely a normalization and the ratio $\rho_{\text{amp}}$ compares input noise amplitudes. The stochastic simulations include frequencies between 10~kHz and 8~GHz. In our calculations, fluctuations below $10$ kHz are assumed to be tracked by calibration. 
\subsection{Error quantities}
The qubit basis consists of the four eigenstates of the $16$-state Hamiltonian with the largest overlaps with product states of the two uncoupled DQDs (its minimum overlap must exceed $0.95$). Let $M_L$ be the $4\times4$ qubit block of the propagator in this basis. $M_L$ is non-unitary when population leaves the logical subspace. For a unitary $U_{\text{tar}}$ on the logical space, the average gate fidelity over pure logical input states is \cite{Pedersen2007}
\begin{equation}
    F(M_L,U_{\text{tar}}) = \frac{\text{Tr}(M_{L}^{\dag}M_L) + |\text{Tr}(U_{\text{tar}}^{\dag}M_L)|^2}{d(d+1)}, \ d = 4,
    \label{eq:avg_gate_fidelity}
\end{equation}
where $M_L=W_L^{\dag}\mathcal{U}_{16}W_L$ such that $W_L$ is the $16 \times 4$ logical basis matrix. The mean leakage is defined as $P_{\text{leak}} = 1-\text{Tr}(M_L^{\dag}M_L)/d$. The target unitary is $R_{ZZ}(\pi/2)=e^{-i\pi Z_eZ_h/4}$ and $L(z_e, z_h) = e^{-iz_eZ_e/2}e^{-iz_hZ_h/2}$.

With $M_{L,0}$ the logical block of the calibrated gate is
\begin{equation}
    I_{\text{cal}} = P_{\text{leak}} + I_{\text{logical}} = 1 - \max_{z} F(M_{L,0}, R_{ZZ}(\pi/2) L(z)), \ z_0 = \text{arg} \max_{z} F(M_{L,0}, R_{ZZ}(\pi/2)L(z))
\end{equation}
evaluated with an independent DOP853 propagation \cite{Prince1981, Virtanen2020} and the leakage $L(M_{L,0})$ is reported too. For the $t_{c,e}/h=t_{c,h}/h=13$ GHz reference point, $I_{\text{cal}} = 7.3 \times 10^{-5}$, $P_{\text{leak}} = 2.8 \times 10^{-5}$, and $I_{\text{logical}} = 4.5 \times 10^{-5}$.

For a unitary $U_{\text{tar}}$,
\begin{equation}
    I_{\text{noise}} = F(M_{L,0}, U_{\text{tar}}) - \langle F(M_{L,\xi}, U_{\text{tar}}) \rangle_{\xi},
\end{equation}
where $M_{L,\xi}$ is the logical block of the propagator of the gate under one noise realization. We use $U_{\text{tar}} = R_{ZZ}(\pi/2)L(z_0)$, and 
\begin{equation}
    1 - \langle F (M_{L,\xi}, R_{ZZ}L(z_0)) \rangle_{\xi} = (1-F_{\text{coh}}) + I_{\text{noise}}
\end{equation}
Note that $I_{\text{noise}}$ is a measure of the decrease in the fidelity relative to the noiseless fidelity. To leading order in independent small noise, $I_{\text{noise}} \approx I_{\varepsilon} + I_{t}$.
\subsection{Gaussian noise model}

We derive the average unitary infidelity from the main text using the entanglement fidelity $F_e$ seen in \cite{Nielsen2002}.
Let $\delta \phi_{\text{qs}}$ denote the fluctuation of the full conditional phase, so that the corresponding unitary is
\begin{equation}
    U_{\text{err}} = \text{exp}\left [-\frac{i}{2}\phi_eZ_e - \frac{i}{2}\phi_hZ_h - \frac{i}{4}\delta \phi_{\text{qs}}Z_eZ_h \right ]
\end{equation}
For independent zero-mean Gaussian commuting phase errors, define
\begin{equation}
    \chi^{\text{deph}}_q = \frac{1}{2}\text{Var}(\phi_q), \ V_{ZZ} = \text{Var}(\delta \phi_{\text{qs}})
\end{equation}
For small changes in the control parameters, we can make the approximation that $\delta \phi_q, \delta \phi_{\text{qs}} \ll 1$. Gaussian averaging and the relation between average and entanglement fidelities yields
\begin{equation}
\begin{aligned}
    \mathcal{I}_{\text{red}} &= \frac{3}{5} - \frac{1}{5}\left [e^{-(\chi^{\text{deph}}_e + \chi^{\text{deph}}_h)} + e^{-(\chi^{\text{deph}}_e + V_{ZZ}/8)} + e^{-(\chi^{\text{deph}}_h + V_{ZZ}/8)} \right ] \\
    &\approx\frac{1}{20}V_{ZZ} + \frac{2}{5}\left (\chi^{\text{deph}}_e + \chi^{\text{deph}}_h  \right ) + O\left((\chi^{\text{deph}})^2,V_{ZZ}^2\right) 
\end{aligned}
\end{equation}

This reduced expression is used for mechanism analysis and architecture optimization, but not as the final fidelity of the calibrated driven gate.

For pure dephasing with frequency susceptibility $D$ (Hz per $\mu$eV) and toggling function $y(t)$, the local exponent is \cite{Ithier2005, Cywinski2008, Green2013}
\begin{equation}
    \chi^{\text{deph}} = 2\pi^2 D^2\int^{f_h}_{f_l} S_{\varepsilon}(f)|Y(f,T)|^2df, \ Y(f,T) = \int^T_0 y(t)e^{i 2\pi f t}dt,
    \label{eq:instanteous_pulse_eqs}
\end{equation}
where $Y$ is the toggling-function Fourier transform. For ideal CPMG-2 ($\pi$ pulses at $T/4$ and $3T/4$),
\begin{equation}
    |Y_2(f,T)|^2 = \frac{256}{(2\pi f)^2} \sin^6\left (\frac{\pi f T}{4} \right )\cos^2\left (\frac{\pi f T}{4} \right )
\end{equation}
Each qubit receives its own contributions:
\begin{equation}
    \chi^{\text{deph}}_q = 2\pi^2 \left [D^2_{qq} \int^{f_{u,q}}_{f_l} S_{\varepsilon} |Y_q|^2 df \right ], \ D_{qq} = -\frac{\delta \varepsilon^{||}_q}{2ht_{c,q}}
\end{equation}
For the instantaneous pulse model, $T = \tau_{ZZ} = 1/(2|f_{ZZ}|)$, quasistatic validity up to $1/T$ and $I^{\text{an}}_{\text{red}} = I_{\text{red}}(V_t + V_{\varepsilon}, \chi^{\text{deph}}_e, \chi^{\text{deph}}_h)$.

Note that $S_{\varepsilon_q}(f)$ is the one-sided detuning PSD in $\mu$eV$^2$/Hz, normalized over the reference band $[f^{\text{ref}}_l, f^{\text{ref}}_u]$.
We then assume that the quasistatic part of the model is integrated to a gate-timescale cutoff. We assume that the $1/f$ spectrum has a bandwidth limited by an infrared cutoff $f^{\text{min}}_{\text{ref}}$ and an ultraviolet cutoff $f^{\text{max}}_u = \text{min}\left (2t_{c,q}/h, 8 \text{ GHz}\right )$. If the spectral weight approaches the charge excitation energy, then the full spin-charge model is needed in lieu of the adiabatic pure-dephasing description. Therefore, the phase-coherence exponent for a single-qubit is
\begin{equation}
    \chi^{\text{deph}}_q = 128B_{\varepsilon,q}D^2_{\varepsilon_q,z} \left (\frac{\pi \tau_{ZZ}}{4} \right )^{\alpha + 1}C_2(\alpha),
\end{equation}
where
\begin{equation}
\begin{aligned}
    C_2(\alpha) &= \int^{\pi f^{\text{max}}_u \tau_{ZZ}/4}_{\pi f^{\text{min}}_{\text{ref}} \tau_{ZZ}/4}du \left (u^{-(\alpha + 2)} \sin^6 u \cos^2 u\right ),
    \label{eq:filter_function_parameters}
\end{aligned}
\end{equation}
\subsection{Finite control detuning filter}
For instantaneous pulses and pure dephasing the control changes the sign of the noise operator, $Z \rightarrow y(t)Z$ and Eq.~\eqref{eq:instanteous_pulse_eqs} applies. During the finite pulses of the gate the control rotates the noise operators, mixing spin and charge, and couples the logical states to the other 12 states, so a scalar toggling function no longer applies. We therefore apply the filter function for arbitrary control in the full $16$-state space that accounts for leakage.
Define $U(t) = U_0(t)U_I(t)$ with $i \hbar \dot{U}_0 = H_0U_0, U_0(0)=1$. Then $i\hbar \dot{U}_I = H_IU_I$ such that \cite{Hangleiter2021, Hangleiter2024Erratum}
\begin{equation}
    H_I(t) = \sum_c \kappa_c \xi_c(t) \tilde{O}_c(t), \ \tilde{O}_c(t) =  U^{\dag}_0(t)O_cU_0(t)
\end{equation}
To first order in the Magnus expansion in the interaction frame,
\begin{equation}
    U_I(T) \simeq e^{-i\mathcal{K}},
\end{equation}
where
\begin{equation}
    \mathcal{K} = \sum_c \frac{\kappa_c}{\hbar} \int^T_0 \xi_c(t)\tilde{O}_c(t)dt = O(\xi)
    \label{eq:magnus_expansion_k}
\end{equation}

Define the $16 \times 4$ matrix $Y=\mathcal{K}W_L \in \mathbb{C}^{16 \times 4}$ and its block $Y_{LL} = W^{\dag}_L\mathcal{K}W_L \in \mathbb{C}^{4 \times 4}$. In the target frame, the logical operator is $M=W^{\dag}_L e^{-i\mathcal{K}}W_L.$ Starting with
\begin{equation}
    M = I_4 -iY_{LL} - \frac{1}{2}W^{\dag}_L\mathcal{K}^2W_L + ...,
\end{equation}
we find
\begin{equation}
\begin{aligned}
    \text{Tr}~M^{\dag}M &= 4 - ||Y||^2_F + ||Y_{LL}||^2_F+...\\
    |\text{Tr} ~M|^2 &= 16 - 4||Y||^2_F + |\text{Tr} ~Y_{LL}|^2+....
\end{aligned}
\end{equation}
Therefore, using \eqref{eq:avg_gate_fidelity},
\begin{equation}
    \mathcal{I}_1 = 1 - \bar F = \frac{(d+1)||Y||^2_F - ||Y_{LL}||^2_F - |\text{Tr}~Y_{LL}|^2}{d(d+1)} = \frac{4|Y_{LL}|^2_F - |\text{Tr} ~Y_{LL}|^2}{20} + \frac{||Y_{\text{leak}}||^2_F}{4}
    \label{eq:leakage_inf},
\end{equation}
where the first term measures logical errors and the second leakage to second order, such that $Y=Y_{\text{logical}} + Y_{\text{leak}}$, over the $d=4$ logical input space. This equation is valid to quadratic order in noise when the noiseless gate exactly implements the target. 

We substitute Eq.~\eqref{eq:magnus_expansion_k} into Eq.~\eqref{eq:leakage_inf}, average with Eq.~\eqref{eq:one_sided_PSD}, and express $\cos(2\pi f \tau)$ as the average of $e^{\pm i 2\pi f \tau}$. This yields
\begin{equation}
\begin{aligned}
    I^{(1)}_{\text{noise}} &= \sum_c \int^{f_{\text{max}}}_{f_l}S_c(f)F_c(f)df, \ F_c(f) = \frac{5A_c(f) - L_c(f) - T_c(f)}{20},\\
    A_c &= \frac{1}{2} \sum_{\pm} ||Y^{\pm}_c||^2, \ L_c = \frac{1}{2} \sum_{\pm} ||Y^{\pm}_{c,LL}||^2, \ T_c = \frac{1}{2}\sum_{\pm}|\text{Tr}~ Y^{\pm}_{c,LL}|^2\\
    Y^{\pm}_c(f) &= \frac{\kappa_c}{\hbar} \int^{T_g}_0 e^{\pm i 2\pi f t} \tilde{O}_c(t)W_Ldt
    \label{eq:freq_domain_infidelity}
\end{aligned}
\end{equation}
For $\tilde{O} = y(t)Z_q$, $I^{(1)}_{\text{noise}}$ reduces to $\frac{2}{5}\chi^{\text{deph}}_q$.

\subsection{Stochastic propagation and Monte Carlo analysis}
We propagate the noiseless control $U_0(t)$ in the interaction picture of the static Hamiltonian $H_S$ with fourth-order Runge-Kutta steps of $2$ ps. The control Hamiltonian is $V_I(t) = e^{iH_st/\hbar}V(t)e^{-iH_s t/\hbar}$. The Fourier transforms of the toggling frame noise operators are then evaluated numerically over $10$ kHz-$8$-GHz, with more resolution near logical and leakage-transition frequencies.
Define constant offsets $x=(x_1,x_2)$ of a noise pair $[(t_e, t_h), (\varepsilon_e, \varepsilon_h)]$. During a single gate of duration $T_g, x_1(t) \approx x_1$ and $x_2(t) \approx x_2$. We propagate the entire driven Hamiltonian to obtain the full evolution operator
\begin{equation}
    U(T_g;x_1, x_2) = \mathcal{T} \exp \left [-\frac{i}{\hbar} \int^{T_g}_0 H(t;x_1, x_2)dt \right ].
\end{equation}
Then we restrict this physical $16$-state evolution to the logical subspace:
\begin{equation}
    P(x_1, x_2) = W^{\dag}_L U(T_g; x_1, x_2)W_L.
\end{equation}
Recall that $F(P,U)$ is the logical gate fidelity of the block $P$ for some unitary $U$. For a noiseless gate, $P_0 = P(0,0)$. With quasistatic noise, every shot sees a different $P(x_1, x_2)$. Therefore, the average fidelity is
\begin{equation}
    \bar F_{\text{qs}} = \int dx_1dx_2p(x_1, x_2)F\left (P(x_1, x_2), U \right )
\end{equation}
for some probability density function $p(x_1,x_2) = p(x_1)p(x_2)$. Thus, we define the infidelity caused by the quasistatic noise sector as the loss relative to the noiseless gate:
\begin{equation}
    I_{\text{qs}} = F(P_0, U) - \bar F_{\text{qs}}.
\end{equation}
We compute $I_{t, \text{qs}} = I_{\text{qs}}(\sigma_{t, \text{qs}}(T_g))$
and assume $x_1, x_2 \sim \mathcal{N}(0, \sigma^2)$. Each static offset propagation keeps the resulting changes in the spectrum, EDSR matrix elements, conditional phase, and leakage. Within the assumed Gaussian independent quasistatic model and the exact Hamiltonian, the remaining approximation is that this sector is constant during one gate.

We employ the spectral representation method for a stationary random process. Define \cite{Grigoriu1993, Shinozuka1991}
\begin{equation}
    x_c(t) = \sum_k \sqrt{2b_k} \cos(2\pi f_k t + \phi_k), \     b_k = \int^{f^{+}_k}_{f^{-}_k} S_c(f)df, \ f_k = \sqrt{f^{-}_kf^{+}_k},
    \label{eq:random_process}
\end{equation}
with independent uniform phases $\phi_k$ for every frequency bin and noise channel. The resulting autocorrelation is $R(\tau) = \sum_k b_k \cos(2\pi f_k \tau)$, which is the discretized version of Eq.~\eqref{eq:one_sided_PSD}. We use $600$ logarithmically spaced bins between 10~kHz and 8~GHz with random phases and Gaussian amplitudes.

Correlations are introduced using independent noise processes $x_1$ and $x_2$, normalized to unit RMS over the reference band, such that  $\xi_{\varepsilon,e}=\sigma_{\varepsilon,\mathrm{LF}}x_1$ and $\xi_{\varepsilon,h}=\sigma_{\varepsilon,\mathrm{LF}}(c_\varepsilon x_1+\sqrt{1-c_\varepsilon^2}x_2)$, and analogously for tunnel noise with $c_t$.

Each noise realization is propagated through the full $16$-state Hamiltonian and we track the change in gate fidelity for a noise realization $x$ via 
\begin{equation}
    \mathcal I_{\mathrm{noise}}
=\left\langle F(M_{L,0},U_{\mathrm{tar}})
-F(M_{L,\xi},U_{\mathrm{tar}})\right\rangle_\xi
    \label{eq:random_process_3}.
\end{equation}

\begin{figure*}[t!]
    \centering
    \includegraphics[
        width=0.9\textwidth
    ]{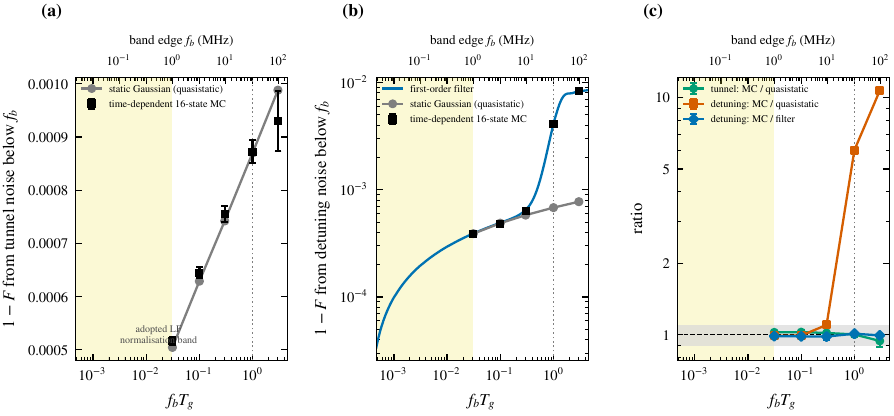}

    \caption{
        Validity of the quasistatic and perturbative noise approximations as a  function of $f_{b}T_g$, where $f_b$ is the cutoff frequency used to test the quasistatic/dynamic split and $T_g$ is the gate time.
        (a) Infidelity $1-F$ from tunnel noise below the cutoff $f_b$. Static Gaussian (quasistatic) approximation compared to exact, time-dependent spin-charge simulation via Monte Carlo.
        (b) Infidelity from detuning noise below $f_b$. Quasistatic approximation compared with first-order detuning filter and time-dependent spin-charge simulation via Monte Carlo.
        (c) Ratio of Monte Carlo simulation to quasistatic approximations for tunnel coupling and detuning noise, as well as for first-order detuning filter approximation.
    }
    \label{fig:quasi_validity}
\end{figure*}

The stochastic propagation includes detuning and tunnel noise simultaneously. Halving the time step or quadrupling the number of frequency bins alters the calculated infidelity by no more than $1\%$ and $4\%$, respectively. To assess the quasistatic approximation, we compare the static Gaussian average with time-dependent propagation of noise below a variable cutoff $f_b$ (Fig.~\ref{fig:quasi_validity}). For a synthesized noise process, the variance of its average over the gate time is
\begin{equation}
    \text{Var}(\bar x) = \sum_k b_k \text{sinc}^2(f_kT_g)
\end{equation}

The static approximation therefore becomes accurate for $f_kT_g\ll1$. For tunnel noise, Fig.~\ref{fig:quasi_validity} tests this criterion for $f_b = 1/T_g$, while the detuning calculation is compared with the finite control filter of Eq. (\ref{eq:freq_domain_infidelity}).

The $42$ candidate geometries derived from preliminary screening and previously calibrated gates are evaluated on $288$ noise realizations. The selected gates and the $t_{c,e}/h=t_{c,h}/h = 13$ GHz reference are re-evaluated on further $192$ independent realizations with spectra, amplitudes, covariance, and gate controls held fixed. This removes bias. Infidelities are then reported as realization means $\widehat{\mathcal I}$ with Monte Carlo standard errors $s/\sqrt{n}$. The gains in Fig.~\ref{fig:optima_plots} are assessed using paired two-sided tests with Holm correction over the $26$ comparisons. For Fig.~\ref{fig:speed_noise}, the fastest gate satisfying $\widehat{\mathcal I}+1.645\mathrm{SE}\leq0.01$ is chosen and re-evaluated using the same approximate one-sided $95\%$ criterion.

The noise threshold amplitudes in Fig.~\ref{fig:requirements} are calculated from the intersection of $\widehat{\mathcal I}$ with $1\%$ infidelity. Assuming equal, independent potential fluctuations within each DQD, the single-dot amplitude $A$ at 1~Hz yields $\sigma_{\varepsilon,\mathrm{LF}}[\mu\mathrm{eV}] = 3.035 A[\mu\mathrm{eV}/\sqrt{\mathrm{Hz}}]$ for a $1/f$ spectrum over the reference band. Noise between 1~Hz and $10$ kHz is included as an additional static Gaussian offset.
\subsection{Coherence and spectroscopic linewidth}

We numerically compute $f_e = \frac{1}{2}\left [ (E_{10} - E_{00}) + (E_{11} - E_{01}) \right ]/h$ and $f_h = \frac{1}{2}\left [(E_{01} - E_{00}) + (E_{11} - E_{10})  \right ]/h$ from the static $16$-state spectra. The dipolar coupling is $f_{ZZ} = |E_{00} - E_{01} - E_{10} + E_{11}|/h$. For Ramsey, $T^{*}_2$ can be obtained via
\begin{equation}
    \chi^{\text{deph}}_{R,q}(t) = 2\pi^2 \int^{f_{\text{max}}}_{f^{\text{min}}_{\text{ref}}} S_{f_q}(f) \frac{\sin^2(\pi ft)}{(\pi f)^2}df, \ \chi^{\text{deph}}_{R,q}(T^{*}_2) = 1
\end{equation}
The quasistatic estimate is $T^{*}_{2, \text{qs}} = 1/(\sqrt{2}\pi \sigma_f)$ with $\sigma^2_f = \int^{1/T_g}_{f_l} S_{f_q}df$, and the quasistatic linewidth is FWHM $= 2 \sqrt{2 \ln 2}\sigma_f$.
\subsection{Correlated noise}
\label{sec:corr_noise}
\subsubsection{Correlated detuning noise}
We introduce $\xi_{\varepsilon, q}$ as a random detuning fluctuation around the operating point such that 
\begin{equation}
    \begin{pmatrix}
        \Delta f_e \\
        \Delta f_h
    \end{pmatrix} = \begin{pmatrix}
        D_{ee} & D_{eh} \\
        D_{he} & D_{hh}
    \end{pmatrix} \begin{pmatrix}
        \xi_{\varepsilon_e}\\
        \xi_{\varepsilon_h}
    \end{pmatrix},
\end{equation}
Considering the qubit frequency's autocorrelation and taking the Fourier transform, we arrive at $\mathbf{S}_f(f)=D\mathbf{S}_{\varepsilon}(f)D^T$ such that
\begin{equation}
\begin{aligned}
    S_{f_e}(f) &= D^2_{ee}S_{ee}(f) + D^2_{eh}S_{hh}(f) + 2D_{ee}D_{eh}\text{Re}S_{eh}(f)\\
     S_{f_h}(f) &= D^2_{he}S_{ee}(f) + D^2_{hh}S_{hh}(f) + 2D_{he}D_{hh}\text{Re}S_{eh}(f)
\end{aligned}
\end{equation}
We neglect detuning-tunnel cross correlations. Notice that even if $S_{eh}$ is negligible, there can nevertheless be correlated qubit-frequency fluctuations. We assume equal marginal spectra such that $S_{ee}(f) = S_{hh} = S_{\varepsilon}(f)$ and $S_{eh}(f) = c_{\varepsilon}(f)S_{\varepsilon}(f)$, where $-1 \leq c_{\varepsilon}(f) \leq 1$ is the correlation coefficient, which depends on the location of the charge traps. Hence, 
\begin{equation}
\begin{aligned}
    S_{f_e}(f) &= S_{\varepsilon}(f)[D^2_{ee} + D^2_{eh} + 2c_{\varepsilon}(f)D_{ee}D_{eh}]\\
    S_{f_h}(f) &= S_{\varepsilon}(f)[D^2_{he} + D^2_{hh} + 2c_{\varepsilon}(f)D_{he}D_{hh}]
\end{aligned}
\end{equation}

Consider the Taylor expansion of $\Delta f_{ZZ}$ around $\varepsilon = 0$:
\begin{equation}
    \Delta f_{ZZ} = \sum_{i\in\{e, h\}} \frac{\partial f_{ZZ}}{\partial \varepsilon_i}\bigg |_{0}\xi_{\varepsilon_i} + \frac{1}{2}\sum_{i,j \in \{e,h\}} \frac{\partial^2 f_{ZZ}}{\partial \varepsilon_i \partial \varepsilon_j} \xi_{\varepsilon_i}\xi_{\varepsilon_j} + \Delta f^{(t)}_{ZZ} + ...,
\end{equation}
where $\Delta f^{(t)}_{ZZ}$ is the lead tunnel coupling model considered in the main text. If we allow correlated detuning noise and correlated tunnel coupling noise, then the leading-order quasistatic variance expression becomes approximately
\begin{equation}
    V_{ZZ} \simeq \pi^2\left [ \mathbf{a}^{\dag} \Sigma_{t}\mathbf{a} + \frac{1}{2}\text{Tr}\left [\left (\mathbf{\mathcal{H}}_{\varepsilon \varepsilon}\Sigma_{\varepsilon} \right )^2\right ] \right ], \ \mathbf{a} = \nabla_t f_{ZZ}/f_0, \, \mathcal{H}_{\varepsilon \varepsilon} = \nabla^2_{\varepsilon}f_{ZZ}/f_0, \ \Sigma_n = \begin{pmatrix}
        \sigma^2_{n,e} & c_n \sigma_{n,e}\sigma_{n,h} \\
        c_n \sigma_{n,e}\sigma_{n,h} & \sigma^2_{n,h}
    \end{pmatrix}, n \in {\varepsilon, t}
\end{equation}
Here, we neglect the residual linear detuning susceptibility. This allows us to subsequently recompute
\begin{equation}
    \chi^{\text{deph}}_q = 2\pi^2 \int^{\infty}_0 S_{f_q}(f)|Y_q(f)|^2df
\end{equation}
The first order infidelities become
\begin{equation}
\begin{aligned}
    \mathcal{I}^{(1)}_{\varepsilon} &= \int^{\infty}_0 df \left [S_{ee}\mathcal{F}_{ee} + S_{hh}\mathcal{F}_{hh} + 2 \text{Re}\left (S_{eh}\mathcal{F}_{he} \right ) \right ]\\
    &= \int^{\infty}_0 S_{\varepsilon}(f)\left [\mathcal{F}_{ee}+\mathcal{F}_{hh} + 2c_{\varepsilon}(f)\text{Re}\mathcal{F}_{he} \right ]df
\end{aligned}
\end{equation}
Importantly, we see that correlation can reduce dominant first-order local detuning errors.
\subsubsection{Correlated tunnel coupling noise}
Under the WKB approximation, the tunnel coupling can be obtained via
\begin{equation}
    t_{c,q} \propto e^{-\mathcal{A}_q}, \ \mathcal{A}_q = \frac{1}{\hbar} \int_{\text{barrier}} \sqrt{2m^*_q\left [U_q(x)-E_q \right ]}dx
\end{equation}
For a common electrostatic fluctuation $\delta \phi(x,t) = X(t)U(x)$, where $X(t)$ is its stochastic amplitude and $U(x)$ is its spatial profile, the WKB action changes, to first order, through the barrier energy relative to the orbital energy via $\delta U_q(x,t)=Q_qX(t)U(x)$,
\begin{equation}
    \delta \mathcal{A}_q \simeq \frac{1}{\hbar} \int_{\text{barrier}} \frac{m^*_qQ_qX[U(x) - u_q]}{\sqrt{2m^*_q[U_q(x) - E_q]}}dx, \ u_q = \int dx |\psi_q(x)|^2U(x)
\end{equation}
We identify
\begin{equation}
    \beta_q = \frac{1}{\hbar} \int_{\text{barrier}} \frac{m^*_q[U(x) - u_q]}{\sqrt{2m^*_q[U_q(x) - E_q]}}dx.
\end{equation}
Thus, since the carriers have opposite signs, 
\begin{equation}
    \delta \mathcal{A}_e = -e\beta_eX, \ \delta \mathcal{A}_h = +e\beta_hX
\end{equation}
so that 
\begin{equation}
    \delta \ln t_{c,e} = +e\beta_e X, \ \delta \ln t_{c,h} = -e\beta_h X
\end{equation}
It follows that $S_{\delta \ln t_{c,e}, \delta \ln t_{c,h}}(f) = -e^2 \beta_e \beta_h S_X(f)$, and hence when $\beta_e\beta_h>0$, the correlation coefficient is $c_t(f) = -1$. Importantly, $\beta_e$ and $\beta_h$ must have the same sign, which occurs if both the hole and the electron have comparable barrier-relative responses. In the weak-interaction limit, correlated tunnel coupling leads to the phase variance
\begin{equation}
    V_{ZZ,t} \simeq \pi^2 \left [\frac{\sigma^2_{t,e}}{t^2_{c,e}} + \frac{\sigma^2_{t,h}}{t^2_{c,h}} + 2c_t \frac{\sigma_{t,e}\sigma_{t,h}}{t_{c,e}t_{c,h}} \right ]
\end{equation}

For anticorrelated tunnel noise, the variance $V_{ZZ,t}$ factorizes as 
\begin{equation}
    V_{ZZ, t} \simeq \pi^2 \left (\frac{\sigma_{t,e}}{t_{c,e}} - \frac{\sigma_{t,h}}{t_{c,h}} \right )^2
\end{equation}
To compute the infidelity decrement, 
\begin{equation}
    I_{t, \text{QS}} = F(P_0, U_{\text{tar}})- \mathbb{E}_{\Sigma_t}[F(P(T), U_{\text{tar}})]
\end{equation}
\section{Refocusing protocol}
\label{sec:refocusing_design}
\subsection{Control Hamiltonian and conventions}

As we saw in the main text, in the parameter regime considered here, the inhomogeneous dephasing time $T^{*}_2$ is comparable to the duration required to accumulate a $\pi$ conditional phase. Dynamical decoupling during the $ZZ$ evolution is therefore required, and the starting point is a spin-echo/CPMG strategy, but implemented with finite-duration control pulses \cite{Jones2003}. We do not assume that the dipolar interaction is turned off during the refocusing pulses. The interaction frame analysis below is used to motivate the pulse design; quantitative finite pulse results are obtained from the $16$-state driven Hamiltonian.

In the rotating frame, each pulse resonant with its own qubit,
\begin{equation}
  \frac{H(t)}{h}
  =-\frac{f_{ZZ}}{4}Z_eZ_h + 
   \frac{f_{R,e}(t)}{2}X_e+\frac{f_{R,h}(t)}{2}X_h
   +\frac{\delta_e(t)}{2}Z_e+\frac{\delta_h(t)}{2}Z_h ,
  \label{eq:app-H}
\end{equation}
with $\delta_q(t)$ the Zeeman noise. We define the rotation angle: 
\begin{equation}
  \theta_q(t)=2\pi\!\int_0^t\! f_{R,q}(t')\,dt' ,
\end{equation}
so a net $\pi$ rotation is $\theta_q(T_p) = \pi$. For a constant drive this gives $T_p = 1/2f_{R,q}$. The conditional phase of
Eq.~\eqref{eq:app-H} advances at $2\pi f_{ZZ}$, so $\Phi_{ZZ}=\pi$ at
$\tau_{ZZ}=1/2f_{ZZ}$.
\subsection{Finite pulses: interaction frame}
With $U(\theta) = e^{-i\theta X/2}$ one has $U^{\dag}ZU = Z\cos \theta + Y \sin \theta$, so during a pulse
\begin{align}
  \tilde H_{ZZ}/h&=-\frac{f_{ZZ}}{4}\bigl[ZZc_ec_h+ZYc_es_h+YZs_ec_h+YYs_es_h\bigr],
  \label{eq:int_frame}
\end{align}
where $c_q = \cos \theta_q$ and $s_q = \sin \theta_q$. Using the first-order Magnus expansion \cite{Blanes2009},
\begin{equation}
  A_q=\!\int\!\cos\theta_q\,dt,\quad B_q=\!\int\!\sin\theta_q\,dt,\quad
  C_{ij}=\!\int\! c_i\,s_j\,dt ,
\end{equation}
with $i,j \in \{e,h \}$. This yields eight coefficients. Importantly, while an ordinary $\pi$ pulse cancels $A_q$, it does not cancel $B_q$.
\subsection{Conjugation procedure}
Suppose we apply a pulse that implements a hole rotation $P_1$ and then a second pulse $P_2 = Z_hP_1Z_h$. Since
\begin{equation}
    Z_hX_hZ_h = -X_h
\end{equation}
the hole drive will change its sign. Thus, if $\theta_h(t)$ describes the first pulse, then the second pulse will become $-\theta_h(t)$. Therefore, it follows that $c_h \rightarrow c_h$ but $s_h \rightarrow -s_h$. Inspecting Eq.~\eqref{eq:int_frame}, $c_es_h \rightarrow -c_es_h$ and $s_es_h \rightarrow -s_es_h$, so $ZY$ and $YY$ vanish.

For single-qubit noise,
\begin{equation}
    Z_q \rightarrow Z_q c_q + Y_qs_q
\end{equation}
After a $\pi$ pulse, the operators acquire a sign reversal. The conjugation then results in the cancellation of $Z_e, Y_e$, and $Z_h$ at first order in the Magnus expansion. For $Y_h$ to cancel, we require $B_h = 0$. Thus, we need
\begin{equation}
\begin{aligned}
    B_h &= \int^{T_p}_0 \sin \theta_h dt = 0\\
    C_{se} &= \int^{T_p}_0 \sin \theta_e \cos \theta_h dt = 0
\end{aligned}
\end{equation}
Thus, we need a pulse for which $B_h$ and $C_{se}$ both vanish.

\subsection{Short-CORPSE protocol}
For a $\pi$ rotation, the CORPSE (Compensation for Off-Resonance with a Pulse Sequence) trajectory was introduced by H. K. Cummins \cite{Cummins2000, Cummins2003} consisting of three rotations given by 
\begin{equation}
    R_x(-\theta)R_{x}(\pi + 2\theta)R_x(-\theta),
\end{equation}
where $\theta$ is fixed by 
\begin{equation}
    B_h = \int \sin \theta_h(t)dt = 0
\end{equation}
A short-CORPSE trajectory under our architecture is given by
\begin{equation}
    (\theta_1, \theta_2, \theta_3) = \left (-0.243064 \pi, 1.486128 \pi, -0.243064 \pi \right ),
\end{equation}
where $\theta = 0.243064\pi$. Due to the symmetry of the short-CORPSE procedure, the hole pulse has a trajectory that satisfies $\cos \theta_h(T_p - t) = - \cos \theta_h(t)$.
Therefore, the product of the electron and hole contributions satisfies $f(T_p - t) = -f(t)$.
An odd function about the midpoint integrates to $0$, hence $C_{se} = 0$. The electron pulse is smoothly enveloped rather than just being a square pulse and only the hole executes the CORPSE pulses. The Rabi frequencies we obtain by evaluating the EDSR matrix elements in the full $16$-state Hamiltonian are, $f_{R,e} \approx 80.1 \text{ MHz}, \text{ and } f_{R,h} = 159.4 \text{ MHz}$.

\section{Final device parameters}
\label{sec:device_params}
\begin{table}[!htbp]
    \scriptsize
    \centering
    \caption{
    Reference-device parameters, exact static properties, and calibrated
    control parameters for the $t_{c,e}/h=t_{c,h}/h=13~\mathrm{GHz}$
    reference gate. Static quantities are obtained from the exact
    $16$-state charge--spin Hamiltonian. Control parameters and noiseless
    gate metrics correspond to the finite-pulse gate after calibration and
    independent DOP853 verification; stochastic detuning and tunnel noise
    are not included in the reported gate infidelity.
    }
    \label{tab:reference_gate}
    \begin{tabular}{lll}
        \toprule
        Quantity & Symbol & Value \\
        \midrule

        \multicolumn{3}{l}{\textit{Device and model parameters}} \\
        \addlinespace[2pt]
        Magnetic field
            & $B$
            & $0.200~\mathrm{T}$ \\

        Electron tunnel coupling
            & $t_{c,e}/h$
            & $13.000~\mathrm{GHz}$ \\

        Hole tunnel coupling
            & $t_{c,h}/h$
            & $13.000~\mathrm{GHz}$ \\

        Electron longitudinal spin-dependent shift
            & $\delta\varepsilon_e^{\parallel}$
            & $1.73~\mu\mathrm{eV}$ \\

        Electron transverse spin-dependent shift
            & $\delta\varepsilon_e^{\perp}$
            & $3.03~\mu\mathrm{eV}$ \\

        Hole longitudinal spin-dependent shift
            & $\delta\varepsilon_h^{\parallel}$
            & $4.23~\mu\mathrm{eV}$ \\

        Hole transverse spin-dependent shift
            & $\delta\varepsilon_h^{\perp}$
            & $5.62~\mu\mathrm{eV}$ \\

        Inter-DQD separation
            & $R$
            & $185~\mathrm{nm}$ \\

        Electron DQD separation
            & $d_e$
            & $75~\mathrm{nm}$ \\

        Hole DQD separation
            & $d_h$
            & $75~\mathrm{nm}$ \\

        Relative permittivity
            & $\epsilon_r$
            & $7.8$ \\

        Screening factor
            & $\eta_{\mathrm{scr}}$
            & $0.41$ \\

        Screened electrostatic kernel
            & $K_{\mathrm{scr}}$
            & $33.62~\mu\mathrm{eV}$ \\

        Screened electrostatic kernel
            & $K_{\mathrm{scr}}/h$
            & $8.13~\mathrm{GHz}$ \\

        Longitudinal magnetic-field gradient
            & $\partial B_{||}/\partial z$
            & $0.40~\mathrm{mT\,nm^{-1}}$ \\

        Transverse magnetic-field gradient
            & $\partial B_{\perp}/\partial z$
            & $0.70~\mathrm{mT\,nm^{-1}}$ \\

        \midrule
        \multicolumn{3}{l}{\textit{Exact static properties}} \\
        \addlinespace[2pt]

        Electron logical frequency
            & $f_e$
            & $5.585~\mathrm{GHz}$ \\

        Hole logical frequency
            & $f_h$
            & $3.89~\mathrm{GHz}$ \\

        Exact longitudinal coupling
            & $|f_{ZZ}|$
            & $20.59~\mathrm{MHz}$ \\

        Leading projected coupling
            & $|f_{ZZ}^{\text{proj}}|$
            & $20.62~\mathrm{MHz}$ \\

        Minimum nonlogical gap
            & $\Delta_{\mathrm{nonlog}}$
            & $9.71~\mathrm{GHz}$ \\

        Minimum logical-code overlap
            & $P_{\mathrm{code,prod}}$
            & $0.98$ \\

        \midrule
        \multicolumn{3}{l}{\textit{Calibrated control and noiseless performance}} \\
        \addlinespace[2pt]

        Pulse duration
            & $T_p$
            & $8.000~\mathrm{ns}$ \\

        Total free-evolution time
            & $T_{\mathrm{free}}$
            & $15.17~\mathrm{ns}$ \\

        Total gate duration
            & $T_g=T_{\mathrm{free}}+2T_p$
            & $31.17~\mathrm{ns}$ \\

        Electron drive amplitude
            & $\varepsilon_{\mathrm{ac},e}$
            & $19.33~\mu\mathrm{eV}$ \\

        Hole drive amplitude
            & $\varepsilon_{\mathrm{ac},h}$
            & $21.47~\mu\mathrm{eV}$ \\

        Electron carrier offset
            & $\delta f_e$
            & $+0.87~\mathrm{MHz}$ \\

        Hole carrier offset
            & $\delta f_h$
            & $-0.81~\mathrm{MHz}$ \\

        Electron local-$Z$ correction
            & $z_e$
            & $0.53~\mathrm{rad}$ \\

        Hole local-$Z$ correction
            & $z_h$
            & $0.55~\mathrm{rad}$ \\

        Noiseless gate infidelity
            & $1-F_{\mathrm{coh}}$
            & $7.30\times10^{-5}$ \\

        Logical leakage
            & $P_{\mathrm{leak}}$
            & $2.84\times10^{-5}$ \\

        \bottomrule
    \end{tabular}
\end{table}

\end{document}